\documentclass[preprint, 5p, twocolumn]{elsarticle}

\usepackage{amssymb}
\usepackage{amsmath}

\usepackage[bookmarks=false,colorlinks]{hyperref}
\hypersetup{
    hyperfootnotes=false,
    pdftitle={When Does the Plasmon-Pole Approximation Work in GW? Insights from Doped and Defective Diamond},    
    pdfauthor={Antonio Cammarata},     
    pdfkeywords={photovoltaics} {diamond} {ab initio} {phonon} {anharmonic} {absorption} {electron-phonon} {coupling} {device},
    colorlinks   = true,
    citecolor=RoyalBlue,
    urlcolor=RoyalBlue,
    linkcolor=RoyalBlue,
    linktocpage=true,
    linktoc=all
}
\usepackage[dvipsnames]{xcolor}
\usepackage{multirow}
\usepackage{graphicx}
\usepackage{nicefrac}

\usepackage{soul}

\journal{Computational Condensed Matter}

\makeatletter
\def\ps@pprintTitle{%
  \let\@oddhead\@empty
  \let\@evenhead\@empty
  \def\@oddfoot{\hfill\thepage\hfill}
  \let\@evenfoot\@oddfoot
}
\makeatother
\makeatletter
\def\ps@pprintTitle{%
  \let\@oddhead\@empty
  \let\@evenhead\@empty
  \def\@oddfoot{\hfill\thepage\hfill}
  \let\@evenfoot\@oddfoot
}
\makeatother

\begin{document}

\begin{frontmatter}


\title{When Does the Plasmon-Pole Approximation Work in GW? Insights from Doped and Defective Diamond}

\cortext[cor1]{Corresponding author}

\author[label1]{Mat\'{u}\v{s} Kaintz\corref{cor1}}
\ead{kaintmat@fel.cvut.cz}

\author[label1]{Antonio Cammarata\corref{cor1}}
\ead{cammaant@fel.cvut.cz}


\begin{abstract}

The accuracy of GW quasiparticle calculations depends critically on the treatment of frequency-dependent screening and the frequency integration strategy. 
In this work, we systematically assess the Godby-Needs (GN) plasmon-pole model, the Farid-Engel (FE) model, and the full-frequency contour-deformation (CD) approach for pristine, doped, and defective diamond, as well as aluminium and copper.
We show that GN reliably reproduces quasiparticle transition energies across a broad range of systems, including diamond at a doping concentration that already leads to degeneracy, charged defects, and insulating defects with deep empty impurity bands.
However, larger discrepancies emerge for highly doped diamond and systems exhibiting impurity-band conduction. 
Comparisons with aluminium and copper further demonstrate that metallicity alone does not determine GN accuracy, which depends instead on the complexity of the screening response and the quasiparticle energy range considered.
Our analysis also reveals that full-frequency convergence depends not only on the number of sampling points but on their distribution along the frequency axis. 
An examination of the imaginary-frequency dielectric response provides further insight into the limitations of the single-pole approximation, while tuning the GN fitting frequency can improve selected quasiparticle transitions at the expense of others. 
These findings provide practical guidance for selecting GW approaches and designing frequency integration grids, highlighting GN as an efficient alternative to full-frequency calculations in many cases while identifying systems that require more carefully tailored frequency-dependent treatments.
\end{abstract}




\end{frontmatter}



\section{Introduction}
\label{sec:introduction}

Diamond is a technologically important wide-bandgap semiconductor with exceptional thermal conductivity, carrier mobility, breakdown field strength, and chemical inertness \cite{WORT200822, ISBERG2004320, PEREZ2020108154}. These physical properties make diamond highly attractive for power electronics \cite{WORT200822, PEREZ2020108154}, quantum technologies \cite{Childress2013}, magnetic sensing \cite{10.1063/1.5095241}, photonics \cite{Aharonovich_2011, Bradac2019}, and high-frequency electronic devices \cite{WORT200822}. 
Intentionally introducing defects and dopants expands its functionality by enabling tunable electrical conductivity, impurity-assisted optical processes, and controlled spin states for quantum information applications \cite{Aharonovich_2011}.
Accurate theoretical description of defect and impurity states, however, remains challenging. 
While Density Functional Theory (DFT) provides a practical starting point, standard exchange-correlation functionals systematically underestimate band gaps and often misplace localised defect levels \cite{RevModPhys.86.253}.
This is particularly significant for wide-band gap semiconductors \cite{RevModPhys.86.253, PhysRevMaterials.3.114601, PhysRevB.63.075205} and for colour centres introducing deep-level states, such as the nitrogen-vacancy centre in diamond \cite{NV_center}. 
These inaccuracies further propagate into predictions of optical transitions, activation energies, and thermodynamic charge-transition levels.

Many-body perturbation theory within the GW approximation substantially improves quasiparticle energies and electronic structure predictions \cite{PhysRevB.88.125205,PhysRevB.75.235102, PhysRevMaterials.3.114601, 10.1021/acs.inorgchem.9b01785}. 
The accuracy and computational cost of GW calculations, however, depend strongly on the treatment of the dynamical screening $W(\mathbf{q},\omega)$ \cite{10.3389/fchem.2019.00377}. 
For intrinsic semiconductors and insulators, plasmon-pole approximations (PPA) provide an efficient representation of the frequency dependence of the dielectric function and are widely used in practical GW calculations \cite{PhysRevB.88.125205}.
In contrast, metallic systems generally require explicit full-frequency (FF) treatments or accurate multipole approaches \cite{PhysRevB.107.155130} due to the presence of low-energy screening and more complex dielectric structure.

Doped semiconductors occupy an intermediate regime between semiconductors and metals.
In such systems, the dielectric response can evolve significantly with doping concentration and defect complexity, challenging the validity of simple plasmon-pole representations. 
Despite the practical importance of doped and defective semiconductors, systematic benchmarks of GW frequency treatments in these crossover regimes remain limited.

In this work, we investigate the performance of plasmon-pole and full-frequency GW approaches for a range of doped and defective diamond systems, including degenerately doped diamond, system containing multiple deep intermediate bands associated with complex defects, defect mediating impurity-band conduction and charged diamond supercells.   
We demonstrate how the accuracy of plasmon-pole approximations depends on the electronic structure and screening characteristics of the system, identifying regimes in which they provide reliable quasiparticle energies and cases where a full-frequency treatment is necessary. 
We further analyse the imaginary-frequency dielectric response to gain insight into the limitations of the single-pole approximation and investigate the extent to which its accuracy can be improved for specific quasiparticle transitions.
Although our study focuses on diamond, the insights gained can help guide the choice of GW frequency treatment in other wide-band-gap semiconductors, where doping and defect engineering can give rise to similarly complex electronic structures and screening responses.

\section{Computational details and methodology}
\label{sec:comp_details}

All calculations are performed using the \textsc{abinit} package \cite{Verstraete2025, Gonze2020, Gonze2005} within the framework of Density Functional Theory (DFT) and many-body perturbation theory in the GW approximation, employing norm-conserving pseudopotentials.
Following previous studies \cite{CAMMARATA2022109237, PhysRevApplied.23.054029}, we adopt the GGA-WC exchange-correlation functional \cite{PhysRevB.73.235116} for the DFT starting point, as it provides accurate structural properties and reliable electronic structure trends for diamond-based systems.
The Brillouin zone is sampled using a $\Gamma$-centred Monkhorst-Pack scheme \cite{PhysRevB.13.5188}, with the k-point density scaled according to the supercell size, ranging from $15\times15\times15$ to $3\times3\times3$ for the largest considered $5\times5\times5$ supercells.
Self-consistent field (SCF) convergence is achieved when the total energy difference between successive iterations falls below $10^{-10}$ eV.
All considered structures are fully relaxed with respect to both the lattice parameters and atomic positions prior to the GW calculations and considered converged when the largest component of the forces acting on the atoms is below $2.5\times 10^{-5}$ eV/\AA{}.
Geometry optimisations were initialised using structures from our previous study  \cite{PhysRevApplied.23.054029}, with the convergence settings adjusted for the present calculations.
Fermi-Dirac smearing corresponding to a temperature of 300 K is also employed.
Trial spin-polarised calculations were performed; however, the total magnetisation converged to zero within a few SCF cycles for all systems considered. 
All reported results are therefore obtained from spin-unpolarised calculations.
To analyse the differences between full-frequency (FF) and plasmon-pole treatments of dynamical screening, we perform one-shot GW (G$_0$W$_0$) calculations \cite{PhysRev.139.A796} using both the contour deformation (CD) approach \cite{PhysRevB.67.155208} and the Godby-Needs (GN) plasmon-pole model \cite{Godby1989}.
The CD approach corresponds to an explicit full-frequency treatment of the screened Coulomb interaction, whereas the GN model approximates the frequency dependence of the dielectric response using information at two frequency points: the static limit $(\omega = 0)$ and a finite imaginary frequency $(\omega = i\omega_p)$.
Rather than specifying the characteristic imaginary frequency $\omega_p$ manually, we allow \textsc{abinit} to determine it automatically using its default plasmon-frequency-based estimation scheme.
The GN plasmon-pole model represents one of the most widely used and reliable plasmon-pole approximations for semiconducting and insulating systems.
Previous benchmark studies have shown that, for diamond, the GN model reproduces numerical full-frequency and experimental band gaps particularly well \cite{PhysRevB.88.125205}.
Owing to its demonstrated accuracy for pristine diamond, the GN model serves as the primary plasmon-pole reference throughout the present work.
To distinguish between deficiencies arising from the plasmon-pole approximation itself and those associated with a particular pole-construction scheme, we additionally perform calculations using the Farid-Engel (FE) plasmon-pole model \cite{PhysRevB.47.15931}. 
Unlike the GN approach, which determines the pole parameters from the dielectric response evaluated at two frequencies, the FE model derives the plasmon-pole parameters from the static dielectric matrix through generalised frequency-sum-rule constraints.
The comparison between GN and FE allows us to assess whether deviations from full-frequency calculations originate primarily from the plasmon-pole approximation itself or from the specific construction of the plasmon-pole model.

\begin{figure}[htb]
\centering
\includegraphics[width=1.0\columnwidth]{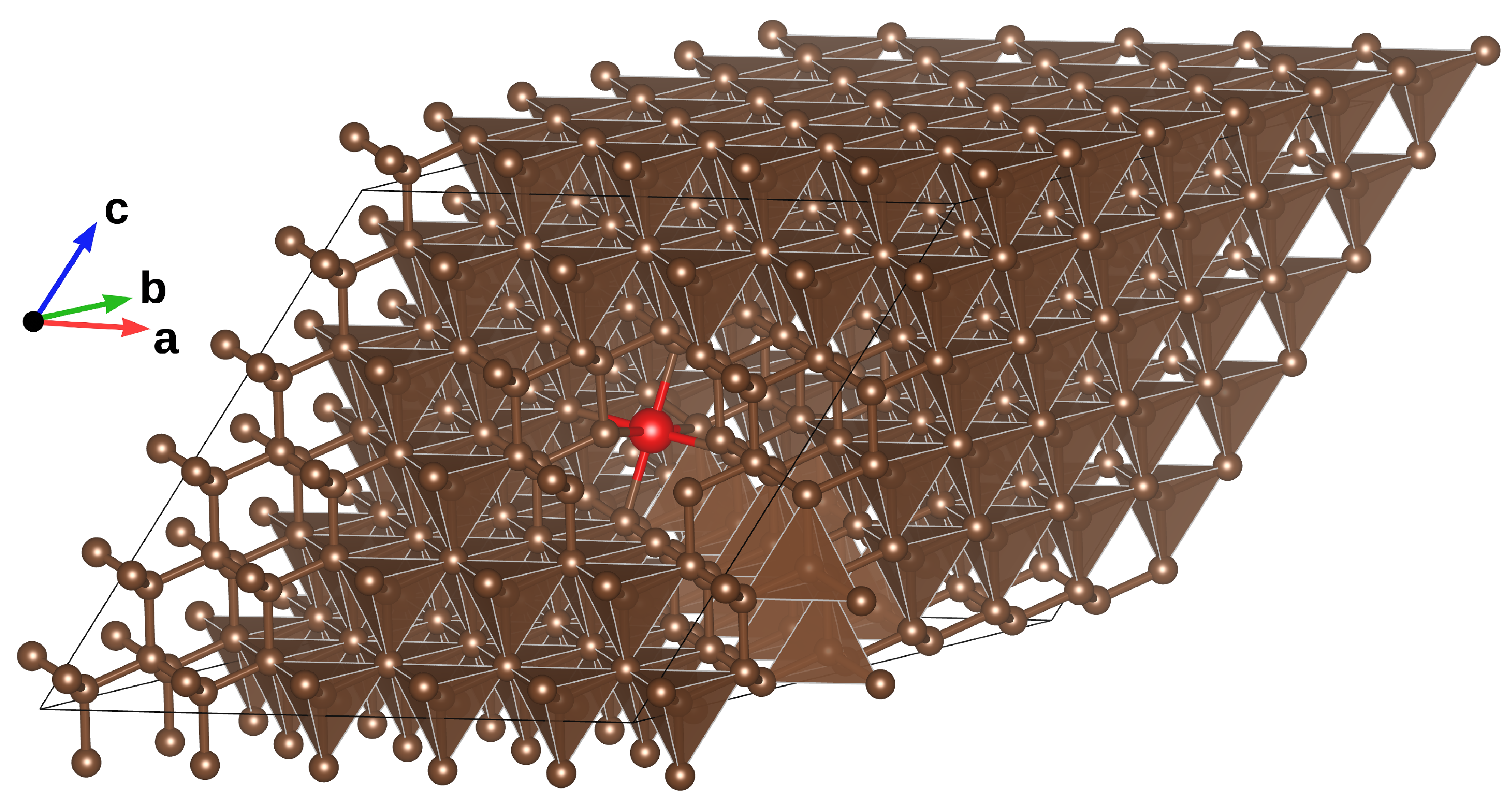}
\caption{An example of supercell containing PV defect. The red sphere represents the phosphorus atom, while the brown spheres indicate the positions of the carbon atoms.}
\label{fig:geo}
\end{figure}

To analyse systems exhibiting different electronic screening and electronic-structure characteristics, we consider:
\begin{enumerate}
 \item \textbf{Degenerately doped semiconductors:} Systems containing substitutional phosphorus (P) and boron (B) defects at 0.4$\%$ and 6.25$\%$ doping concentrations, respectively.
 
 \item \textbf{System containing deep multiple intermediate bands (IBs):} A system containing a boron-vacancy-boron (BVB) defect complex at 0.4$\%$ defect concentration, introducing three intermediate bands within the band gap.
 
 \item \textbf{System exhibiting impurity-band conduction:} A system containing a phosphorus-vacancy (PV) complex at 1.85$\%$ defect concentration.
 
 \item \textbf{Charged diamond supercells:} Systems containing P$^+$ and PV$^-$ defects at 6.25$\%$ and 1.85$\%$ defect concentrations, respectively.
\end{enumerate}
The selected concentrations are chosen to emphasise the targeted electronic-structure features and screening regimes relevant for the present benchmark study.
An example of model geometry corresponding to the PV-doped structure is reported in \autoref{fig:geo}.

To achieve a reasonable balance between computational cost and the broad range of systems considered, particularly for low dopant concentrations requiring large supercells, the convergence level of the computational parameters is adjusted according to the system size.
High-concentration systems are treated using more stringent convergence settings, while moderately relaxed convergence criteria are employed for larger low-concentration supercells in order to maintain computational feasibility.
Although the overall convergence level varies between systems due to computational constraints associated with supercell size, all direct comparisons between contour deformation and plasmon-pole calculations are performed using identical computational settings for a given system. 
As the primary objective of the present study is to assess the relative performance of different frequency treatments rather than to establish fully converged quasiparticle energies, the number of considered bands is selected to achieve band-gap convergence within approximately 30 meV, whereas relaxed dielectric matrix cutoffs are adopted for larger supercells.
We summarise the varying simulation parameters in \autoref{tab:convergence_parameters}. 
Furthermore, the cut-off energy of the planewave set used to generate the exchange part of the self-energy operator ($E_{\text{cutsigx}}$) is set to 1632.68 eV for all the calculations.

\begin{table*}[htbp]
\centering
\begin{tabular}{lccccccccc}
\hline\hline
\rule{0pt}{3ex}\textbf{Defect} & \textbf{B} & \textbf{P} & \textbf{PV} & \textbf{BVB} & \textbf{P$^+$} & \textbf{PV$^-$} & \textbf{C} & \textbf{Al} & \textbf{Cu}  \\ [0.5ex]
\hline
\rule{0pt}{2.5ex}Concentration [\%] & 6.25 & 0.4 & 1.85 & 0.4 & 6.25 & 1.85 & - & - & - \\
$E_{\text{cut}}$ [eV] & 816.34 & 544.23 & 816.34 & 544.23 & 816.34 & 816.34 & 816.34 & 816.34 & 816.34  \\
$E_{\text{cuteps}}$ [eV] & 163.27 & 40.82 & 40.82 & 40.82 & 163.27 & 40.82 & 190.48 & 190.48 & 190.48  \\
Number of bands & 225 & 2500 & 500 & 2500 & 225 & 500 & 80 & 80 & 80 \\ [0.5ex]
\hline\hline
\end{tabular}
\caption{Computational parameters for the considered defect configurations and pristine systems, including defect concentration, plane-wave kinetic energy cutoff ($E_{\text{cut}}$), dielectric matrix plane-wave energy cutoff ($E_{\text{cuteps}}$), and the number of considered bands.}
\label{tab:convergence_parameters}
\end{table*}

To analyse whether reducing the number of bands or the dielectric-matrix plane-wave energy cutoff affects the comparison between the two methods, we benchmark the differences between the GN model and CD results obtained with reduced and fully converged parameters.
To cover a variety of electronic structures, we consider three representative systems: pristine diamond, B-doped diamond and BVB-doped diamond, with defect concentrations of 6.25 and 1.85 $\%$, respectively.
The BVB concentration considered here provides a smaller, computationally tractable proxy for the BVB system at 0.4 $\%$ concentration, for which performing fully converged calculations would be computationally very demanding.
We consider four convergence settings: fully converged calculations, calculations with a reduced dielectric-matrix plane-wave energy cutoff, calculations with a reduced number of bands, and calculations with both parameters reduced simultaneously. 
The corresponding simulation parameters are reported in \autoref{tab:benchmark_parameters}.
The k-points and electronic transitions used to evaluate the QP energy differences are specified separately for each system in their corresponding subsections: B-doped diamond (\autoref{sec:B_P}), pristine diamond (\autoref{sec:limit_cases}), and BVB-doped diamond (\autoref{sec:BVB_PV}).

Our results (\autoref{tab:convergence_benchmarks}) show that the sensitivity of the GN and CD differences to the convergence parameters depends on the system and the electronic states considered. 
In general, reducing the dielectric-matrix cutoff (\texttt{ecuteps}) while retaining a converged number of bands has a relatively small effect on the differences between the methods. 
This is particularly evident for B-doped and pristine diamond, where the changes in the GN to CD differences remain relatively modest. 
A similar behaviour is observed for the BVB system, although the intermediate-band positions exhibit somewhat larger variations than the band gap.

On the other hand, reducing the number of bands has a more pronounced effect, particularly for the band edges in pristine diamond and the intermediate-band positions in the BVB system.
The strongest sensitivity to the simultaneous reduction of both parameters is observed in the case of the B system, where the differences between methods change dramatically and even reverse sign. 
This highlights the risk of introducing artificial agreement between the methods when both convergence parameters are reduced simultaneously.

Overall, these benchmarks support our choice of reducing \texttt{ecuteps} while retaining a converged number of bands in the calculations of the larger systems. 
Although the magnitude of the changes depends on the system and the QP states considered, this strategy generally preserves the trends of GN model and CD differences considerably better than reducing the number of bands. 
The results therefore suggest that the reduced dielectric cutoff provides a reasonable computational compromise for investigating the differences between the two frequency treatments.

\begin{table*}[htbp]
\centering
\begin{tabular}{l|cc|cc|cc}
\hline\hline
\rule{0pt}{3ex}
& \multicolumn{2}{c|}{\textbf{Boron 6.25\%}}
& \multicolumn{2}{c|}{\textbf{Pristine diamond}}
& \multicolumn{2}{c}{\textbf{BVB 1.85\%}} \\

\rule{0pt}{2.5ex}%
\textbf{Convergence}
& $\mathbf{E_{\text{cuteps}}}$ $\textbf{[eV]}$  & \textbf{Bands}
& $\mathbf{E_{\text{cuteps}}}$ $\textbf{[eV]}$ & \textbf{Bands}
& $\mathbf{E_{\text{cuteps}}}$ $\textbf{[eV]}$ & \textbf{Bands} \\
[0.5ex]
\hline

\rule{0pt}{2.5ex}%
Fully converged
& 163.27  & 225
& 190.48 & 80
& 136.06 & 500  \\

Reduced $E_{\text{cuteps}}$
& 40.82 & 225
& 40.82 & 80
& 40.82 & 500 \\

Reduced bands
& 163.27 & 100
& 190.48 & 20
& 136.06 & 250 \\

Both reduced
& 40.82 & 100
& 40.82 & 20
& 40.82 & 250 \\
[0.5ex]
\hline\hline
\end{tabular}

\caption{
Convergence parameters used for the benchmark calculations of boron-doped diamond (6.25\%), pristine diamond and BVB-doped diamond (1.85\%). The dielectric-matrix plane-wave energy cutoff ($E_{\text{cuteps}}$) and number of bands are reported for each system and convergence setting.
}
\label{tab:benchmark_parameters}
\end{table*}

\begin{table*}[htbp]
\centering
\small
\begin{tabular}{l|ccc|ccc|cccc}
\hline\hline
\rule{0pt}{3ex}
& \multicolumn{3}{c|}{\textbf{Boron 6.25\% GN - CD [meV]}}
& \multicolumn{3}{c|}{\textbf{Diamond GN - CD [meV]}}
& \multicolumn{4}{c}{\textbf{BVB 1.85\% GN - CD [meV]}} \\

\rule{0pt}{2.5ex}%
\textbf{Convergence}
& $\mathbf{\Delta VBM_{\Gamma}}$ & $\mathbf{\Delta CBM_{3/11}}$ & $\mathbf{\Delta E_g}$
& $\mathbf{\Delta VBM_{\Gamma}}$ & $\mathbf{\Delta CBM_{2/5}}$ & $\mathbf{\Delta E_g}$
& $\mathbf{\Delta E_g}$ & $\mathbf{\Delta IB_1}$ & $\mathbf{\Delta IB_2}$ & $\mathbf{\Delta IB_3}$ \\
[0.5ex]
\hline
\rule{0pt}{2.5ex}%
Fully converged 
&$-231.8$ & $-125.5$ & $-235.8$
& $-16.3$ & $+2.9$ & $-30.0$
& $-18.4$ & $+118.1$ & $+87.0$ & $+12.9$ \\

 Reduced $E_{\text{cuteps}}$
& $-241.9$ & $-133.5$ & $-243.4$
& $-9.4$ & $+3.9$ & $-21.8$
& $-29.0$ & $+127.6$ & $+92.6$ & $+15.8$ \\

Reduced bands
& $-243.2$ & $-127.4$ & $-249.7$
& $-54.0$ & $-35.0$ & $-72.3$
& $-6.1$ & $+203.2$ & $+197.9$ & $+73.0$ \\

 Both reduced
& $+31.9$ & $+101.6$ & $+9.0$
& $-20.7$ & $-12.9$ & $-41.2$
& $-16.3$ & $+185.0$ & $+170.9$ & $+62.8$ \\
[0.5ex]
\hline\hline
\end{tabular}

\caption{
Dependence of the differences between the Godby--Needs (GN) plasmon-pole model and full-frequency contour-deformation (CD) calculations on the convergence parameters used for boron-doped diamond (6.25\%), pristine diamond and BVB-doped diamond (1.85\%). Reported quantities correspond to band-edge ($\mathrm{\Delta VBM}$, $\mathrm{\Delta CBM}$), band-gap ($\mathrm{\Delta E_g}$) and intermediate-band ($\mathrm{\Delta IB}$) differences ($\Delta=\mathrm{GN}-\mathrm{CD}$) in meV. For BVB-doped diamond, the intermediate-band positions are referenced to the valence-band maximum. The first row shows the results obtained with fully converged parameters, while the subsequent rows show the effect of reducing the dielectric-matrix energy cutoff ($\texttt{ecuteps}$), the number of bands, or both parameters simultaneously.
}
\label{tab:convergence_benchmarks}
\end{table*}

\section{Results and discussion}
In this section, we analyse the differences between the results obtained using different GW methods, namely the band-gap widths and the positions of impurity levels within the band gap.
We determine for which types of systems and at which concentrations the plasmon-pole models begin to lose accuracy, and whether the use of full-frequency techniques is justified given their substantially higher computational cost.
Indeed, we observe that the CD GW calculations are approximately one order of magnitude more expensive than the PPM calculations.
This increase roughly follows the increase in the number of frequencies treated during the calculation: the GN model requires dielectric matrices at only two frequencies, whereas 20-60 frequencies are considered in the CD calculations performed in the present benchmark.
In the following discussion, CD frequency grids are specified by the maximum real frequency $\omega_{\Re_{\text{max}}}$ together with the number of real ($\Re$) and imaginary ($\Im$) frequency points. 

Unless stated otherwise, the real-frequency grid is sampled uniformly between 0 and $\omega_{\Re_{\text{max}}}$.
For the imaginary-frequency grid, only the number of sampling points is selected explicitly.
The corresponding frequency positions are determined automatically by \textsc{abinit} using its default non-uniform sampling procedure, in which the maximum imaginary frequency is located at $\omega_{\Im_{\text{max}}}=5\times\omega_p$, where $\omega_p$ is the plasma frequency estimated internally as described in \autoref{sec:comp_details}.

\subsection{Degenerate semiconductors - Boron (c. 6.25$\%$) and phosphorus (c. 0.4$\%$)}
\label{sec:B_P}
\begin{figure}[htb]
\centering
\includegraphics[width=1.0\columnwidth]{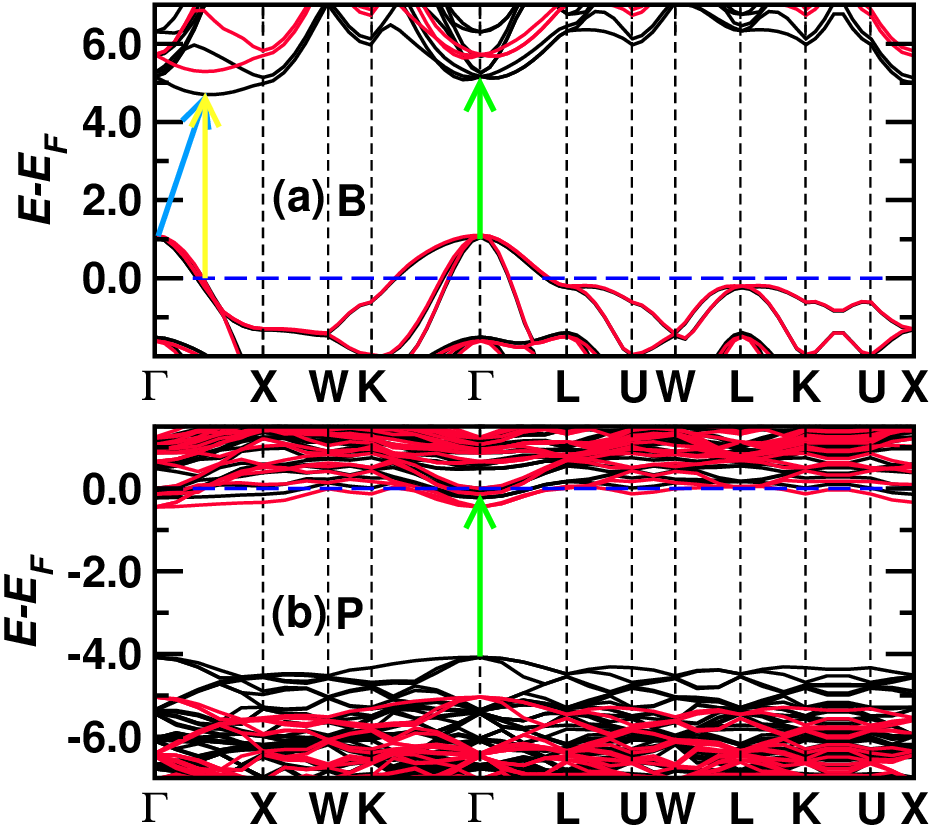}
\caption{Electronic band structures of (a) B-doped diamond (6.25\%) and (b) P-doped diamond (0.4\%). The black and red lines correspond to the DFT and GW-corrected band structures, respectively. The Fermi level is set to 0 eV relative to the DFT band structure and is indicated by the dashed blue line. The coloured arrows indicate the quasiparticle transitions considered in the comparison between the GN and CD approaches: for B-doped diamond, $\Delta \mathrm{VBM}_{\Gamma}$ (green), $\Delta \mathrm{CBM}_{3/11}$ (yellow), and $\Delta \mathrm{E}_{g}$ (blue), while for P-doped diamond, $\Delta \mathrm{E}_{g}$ (green).}
\label{fig:BS_Degenerate}
\end{figure}

At the concentrations considered in this work, diamond doped with substitutional boron (B) and phosphorus (P) exhibits degenerate semiconducting behaviour, as the impurity bands introduced by the defects merge with the valence- and conduction-band edges of diamond, respectively.
Among all investigated diamond-based systems, these structures are expected to exhibit the most metallic-like electronic behaviour due to the presence of free carriers and the resulting enhanced electronic conductivity.
Owing to the strong hybridisation between impurity- and host-derived states, the identification of distinct impurity levels becomes ambiguous.
Therefore, for these systems we focus primarily on the band-gap differences between the investigated GW approaches, where the band gap is defined as the energy difference between the valence-band maximum (VBM) and conduction-band minimum (CBM), including the merged impurity bands.
As shown in \autoref{fig:BS_Degenerate}, the B-doped structure exhibits an indirect band gap.
Consequently, we report the band-edge energy differences of the VBM at $\Gamma$ and the CBM at $\mathbf{k}_{\mathrm{CBM}}=(\nicefrac{3}{11},\nicefrac{3}{11},0)$ together with the resulting band-gap width ($E_g = E_{\mathrm{CBM}} - E_{\mathrm{VBM}}$).
The CBM wavevector, $\mathbf{k}_{\mathrm{CBM}}$ corresponds to the point on the Monkhorst-Pack mesh closest to the true CBM, identified from the band structure along high-symmetry paths in the Brillouin zone.
The same approach is adopted throughout this study.
In contrast, the P-doped structure exhibits a direct band gap and only the corresponding band-gap width is reported.

The first observation from \autoref{tab:degenerate_table} is that the differences between the GN and CD calculations are considerably larger for the system with the higher dopant concentration (B).
This behaviour is expected, as increasing dopant concentration progressively modifies the electronic structure and gives rise to a more metallic screening regime.
Interestingly, the GN model reproduces the CD band-edge energies at $\mathbf{k}_{\mathrm{CBM}}$ significantly better than at the $\Gamma$ point (VBM), suggesting that the discrepancy between the two approaches cannot be described by a simple rigid energy shift and instead exhibits a pronounced \textbf{k}-point dependence.
To analyse the influence of different frequency integration grids, we consider the CD calculation employing 40 real ($\Re$) and 16 imaginary ($\Im$) frequencies as the most accurate reference calculation.
By examining the different grids, it becomes apparent that increasing the sampling density in the low-energy region is considerably more effective than extending the frequency range towards higher energies.
In fact, the frequency grid containing 20 $\Re$ and 8 $\Im$ points with $\omega_{\text{max}}=27.21$ eV produces results nearly as accurate (B-doped case) or even more accurate (P-doped case) than the denser 30 $\Re$ 12 $\Im$ grid extending to $\omega_{\text{max}}=54.42$ eV.  
A substantial portion of the CD correction relative to GN is already recovered using only 11 frequencies (6 $\Re$, 5 $\Im$) with $\omega_{\text{max}}=12.5$ eV.
The trend in the GN - CD band-gap difference between the coarsest (6 $\Re$, 5 $\Im$) and the densest (40 $\Re$, 16 $\Im$) grids is fairly similar for both systems, with the magnitude of the discrepancy approximately doubling: $-126 \rightarrow -235$ meV for B-doped diamond and $-52 \rightarrow -96$ meV for P-doped diamond.
In contrast, the band-edge energy difference at $\mathbf{k}_{\mathrm{CBM}}$ shows only a weak dependence on the frequency grid, with the exception of the 20 $\Re$, 8 $\Im$, $\omega_{\text{max}}=54.42$ eV calculation. 
For this particular grid, the resulting band-edge energy differs more from the densest CD reference than the corresponding GN value, indicating that the incomplete frequency sampling introduces a larger error than the plasmon-pole approximation itself.
As will become apparent from the PV defect discussed in the following section, accurate treatment of the sub-band-gap frequency region can be essential for converging impurity-related quasiparticle energies.
Therefore, to assess whether the remaining GN-CD difference for the P-doped system could originate from unresolved low-energy screening contributions associated with intraband transitions, we additionally augment the densest frequency grids of both systems with a dense set of 20 frequencies below 6 eV. 
The results differ by only a few meV from those obtained with the original 40 $\Re$, 16 $\Im$ grids, indicating that the smaller GN-CD discrepancy observed for P-doped diamond is not a consequence of its low-energy screening being confined to a narrow frequency range that is insufficiently sampled by the original grid (see the 59 $\Re$, 16 $\Im$ grid in \autoref{tab:degenerate_table}.
Furthermore, the GN model performs significantly better than the FE model.
Interestingly, the deterioration of the FE model is most pronounced for the lower doping concentration.
This observation suggests that the explicit use of information at a second frequency point in the GN model provides a substantial advantage over the FE approach, which derives its plasmon-pole parameters from the static dielectric response and frequency-sum-rule constraints.

We conclude that, for low dopant concentrations, the GN model reproduces the corresponding CD band gaps to within approximately 100 meV.
At the same time, CD calculations employing only a limited number of frequency points concentrated in the low-energy region already recover a significant fraction of the full-frequency correction.
For higher dopant concentrations, explicit full-frequency treatments become increasingly important, while the computational effort should be preferentially focused on improved low-energy sampling rather than extending the frequency range to very high energies.
Finally, when computational constraints preclude the use of full-frequency techniques, the GN model should be preferred over the FE model, particularly at low dopant concentrations.

\begin{table*}[htbp]
\centering
\begin{tabular}{ccccccc}
\hline\hline
\rule{0pt}{3ex} & & \multicolumn{3}{c}{\textbf{Boron 6.25\% GN - CD [meV]}} & \multicolumn{2}{c}{\textbf{Phosphorus 0.4\% GN - CD [meV]}} \\
\rule{0pt}{2.5ex}\textbf{Points ($\Re$, $\Im$)} & $\mathbf{\omega_{\text{max}}}$ \textbf{[eV]} & $\mathbf{\Delta VBM_{\Gamma}}$ & $\mathbf{\Delta CBM_{3/11}}$ & $\mathbf{\Delta E_g}$ & & $\mathbf{\Delta E_g}$ \\ [0.5ex]
\hline
\rule{0pt}{2.5ex}40, 16 & 59.86 & $-229$ & $-117$ & $-235$ & & --- \\
40, 16 & 54.42 & $-232$ & $-126$ & $-236$ & & $-96$ \\
30, 12 & 54.42 & $-208$ & $-118$ & $-213$ & & $-75$ \\
20, 8  & 54.42 & $-134$ & \hphantom{0}$+41$ & $-128$ & & $-58$ \\
20, 8  & 40.82 & $-179$ & $-112$ & $-181$ & & $-66$ \\
20, 8  & 27.21 & $-201$ & $-108$ & $-204$ & & $-81$ \\
6, 5  & 12.50 & $-128$ & $-103$ & $-126$ & & $-52$ \\
12, 8$^{*}$ & 33.50 & --- & --- & --- & & $-61$ \\
12, 5$^{*}$ & 33.50 & $-128$ & $-103$ & $-126$ & & $-52$ \\
59, 16$^{\dagger}$ & 54.42&$-206$&$-126$&$-209$&&$-99$ \\ [0.5ex]
\hline
\rule{0pt}{3ex}\textbf{GN - FE} & --- & $\mathbf{+43}$ & $\mathbf{+147}$ & $\mathbf{+44}$ & & $\mathbf{+181}$ \\ [0.5ex]
\hline\hline
\end{tabular}
\caption{Dependence of the differences between the Godby--Needs (GN) plasmon-pole model and full-frequency contour deformation (CD) calculations on the frequency grid parameters used in the CD treatment for degenerately doped diamond systems. Reported quantities correspond to band-edge and band-gap differences ($\Delta = \mathrm{GN}-\mathrm{CD}$) in meV. The final row shows the difference between the GN and Farid--Engel (FE) plasmon-pole models. Rows marked by an asterisk employ non-uniform real-frequency grids with enhanced low-energy sampling: 0-12.5 eV sampled with a spacing of 2.5 eV and 12.5-33.5 eV sampled with a spacing of 3.5 eV, while the row marked by a dagger employs enhanced low-energy sampling obtained by merging the original frequency grid with an additional grid spanning the range 0-6 eV.
}
\label{tab:degenerate_table}
\end{table*}

\subsection{System containing deep multiple intermediate bands and system exhibiting impurity-band conduction - Boron-vacancy-boron (c. 0.4$\%$) and phosphorus-vacancy (c. 1.85$\%$) defects}
\label{sec:BVB_PV}

\begin{figure}[htb]
\centering
\includegraphics[width=1.0\columnwidth]{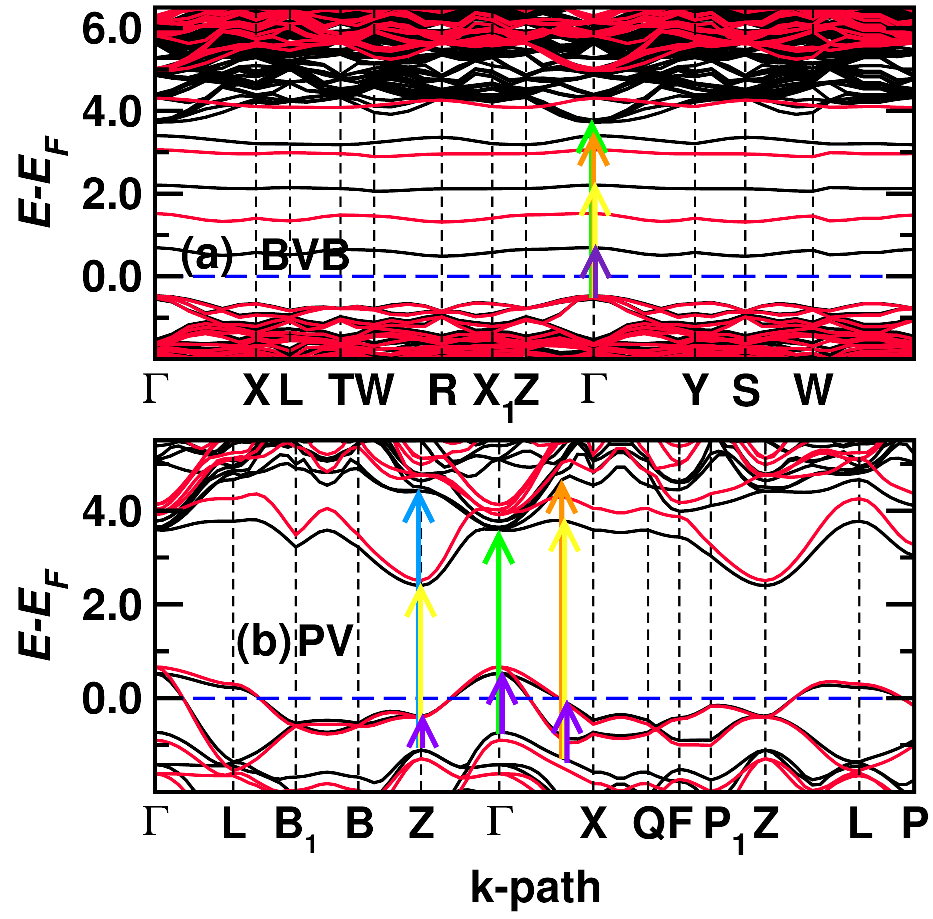}
\caption{Electronic band structures of (a) the BVB defect (0.4\%) and (b) the PV defect (1.85\%). The black and red lines correspond to the DFT and GW-corrected band structures, respectively. The Fermi level is set to 0 eV relative to the DFT band structure and is indicated by the dashed blue line. The coloured arrows indicate the quasiparticle transitions considered in the comparison between the GN and CD approaches. For BVB, the longest arrow represents the transition between the valence-band maximum and conduction-band minimum at $\Gamma$ (green), while the shorter arrows denote transitions from the valence-band maximum to the first, second, and third impurity bands at $\Gamma$, $\Delta \mathrm{IB}_{1}$ (purple), $\Delta \mathrm{IB}_{2}$ (yellow), and $\Delta \mathrm{IB}_{3}$ (orange), respectively. For PV, the longest arrows indicate the transitions between the VBM and CBM at $\Gamma$ (green), $\mathbf{k}_{\mathrm{IB}_{2,\min}}$ (blue), and $\mathbf{k}_{\mathrm{IB}_{2,\max}}$ (orange), while the shorter arrows denote transitions from the VBM to the first and second impurity bands, $\Delta \mathrm{IB}_{1}$ (purple) and $\Delta \mathrm{IB}_{2}$ (yellow), respectively. Arrows corresponding to transitions at the same $\mathbf{k}$-point are slightly horizontally displaced for clarity.}
\label{fig:BS_BVB_PV}
\end{figure}

The boron-vacancy-boron (BVB) defect introduces three impurity bands (IBs) within the diamond band gap with varying energy separation (see \autoref{fig:BS_BVB_PV}). 
Since all IBs are empty and located deep within the band gap, the system remains insulating.
In fact, the valence- and conduction-band edges are only weakly affected by the presence of the defect and largely preserve the characteristics of pristine diamond.
In contrast, the phosphorus-vacancy (PV) defect introduces two impurity bands within the host band gap: \textit{a)} an impurity band located above the VBM with an occupation of three electrons out of a maximum capacity of four, which slightly overlaps with the bulk VBM, and \textit{b)} an empty impurity band touching the CBM.
Since impurity band \textit{a)} overlaps with the host valence band, the system can still formally be classified as a degenerate semiconductor.
However, the distinction between host- and defect-derived states remains much clearer than in the case of the substitutional B and P defects, indicating a lower degree of orbital hybridisation.
Furthermore, the bulk VBM is located significantly below the Fermi level, while the partially occupied impurity band exhibits a width of approximately 1.4 eV.
Consequently, charge transport is expected to occur predominantly through the impurity band rather than through the host valence band, placing the system in the impurity-band-conduction regime.

The BVB system exhibits a direct bulk band gap at $\Gamma$, while the maxima of all three intermediate bands are also located at $\Gamma$.
In contrast, the minima of the individual intermediate bands occur at different \textbf{k}-points.
Given the narrow dispersion of the intermediate bands and the fact that their maxima coincide at $\Gamma$, we report the band gap and the positions of the intermediate bands relative to the VBM only at $\Gamma$.

The PV-doped structure also exhibits a direct band gap at $\Gamma$.
Furthermore, the partially occupied impurity band located near the VBM attains its maximum at $\Gamma$.
In contrast, the minimum of the empty impurity band located below the CBM is found at $\mathbf{k}_{\mathrm{IB_{2,min}}}=(\nicefrac{2}{5},\nicefrac{2}{5},\nicefrac{2}{5})$, while its maximum is located at $\mathbf{k}_{\mathrm{IB_{2,max}}}=(-\nicefrac{1}{5},\nicefrac{1}{5},0)$.
Therefore, for the PV defect we report both the band-gap differences and the impurity-level positions, where the impurity bands are referenced to the VBM  evaluated at $\Gamma$, $\mathbf{k}_{\mathrm{IB_{2,min}}}$ and $\mathbf{k}_{\mathrm{IB_{2,max}}}$.

Similarly to the analysis of the degenerate semiconductors, we take the densest frequency grids considered for each system as the most accurate reference calculations.
These correspond to the 59 $\Re$, 12 $\Im$ non-uniform grid with $\omega_{\Re_{\mathrm{max}}}=54.42$ eV for the BVB defect and the 79 $\Re$, 20 $\Im$ non-uniform grid with identical $\omega_{\Re_{\mathrm{max}}}$ for the PV defect.
The motivation for selecting these grids as the reference will become apparent in the following discussion.
The first notable observation from the BVB results in \autoref{tab:bvb_grid_convergence} is that the densest CD grids exhibit excellent agreement with the GN plasmon-pole model for both the band gap width and the positions of the intermediate bands.
This observation suggests that the GN plasmon-pole model provides an accurate description of the dynamical screening in this system and that the larger discrepancies observed for coarser CD grids likely originate from frequency-integration errors rather than from a breakdown of the plasmon-pole approximation.
A closer inspection of the different frequency grids reveals that the convergence behaviour of the individual intermediate bands is not uniform.
Particularly noteworthy is the comparison between the 30 $\Re$, 12 $\Im$, $\omega_{\Re,\mathrm{max}}=27.21$ eV grid, which provides denser sampling of the low-energy region, and the 40 $\Re$, 12 $\Im$, $\omega_{\Re,\mathrm{max}}=54.42$ eV grid, which extends the integration to substantially higher frequencies.
First, both grids were merged with an auxiliary low-energy grid containing 20 real-frequency points spanning the range 0-6 eV, yielding non-uniform 49 $\Re$, 12 $\Im$, $\omega_{\Re,\mathrm{max}}=27.21$ eV and 59 $\Re$, 12 $\Im$, $\omega_{\Re,\mathrm{max}}=54.42$ eV grids.
Second, the 30 $\Re$, 12 $\Im$, $\omega_{\Re,\mathrm{max}}=27.21$ eV grid was augmented with 20 additional real-frequency points between 27.21 and 54.42 eV, resulting in a non-uniform 50 $\Re$, 12 $\Im$, $\omega_{\Re,\mathrm{max}}=54.42$ eV grid.
Subsequently, the self-energies were recalculated for all merged grids.
As shown in \autoref{tab:bvb_grid_convergence}, enhanced sampling of the sub-band-gap region produces only negligible changes relative to the corresponding original grids.
In contrast, extending the frequency integration towards higher energies systematically improves the agreement with the GN model.
This indicates that the low-energy dielectric response is already sufficiently described by the original grids and confirms that the remaining convergence is primarily associated with the treatment of higher-energy screening contributions.
Consequently, the frequency grids exhibiting the most robust convergence behaviour yield band-gap widths and impurity-level positions that are nearly identical to those obtained within the GN plasmon-pole model.
This demonstrates that the GN approximation provides an excellent description of the dynamical screening for this insulating defect system.
Importantly, the same level of agreement is not observed for the FE plasmon-pole model, indicating that the excellent performance arises specifically from the GN parametrisation rather than from the use of a plasmon-pole approximation in general.

\begin{table*}[htbp]
\centering
\begin{tabular}{cccccc}
\hline\hline
\multicolumn{6}{c}{\textbf{Boron-Vacancy-Boron 0.4\% GN - CD [meV]}} \\ 
\rule{0pt}{3ex}\textbf{Points ($\Re,\Im$)} & $\mathbf{\omega_{\max}}$ \textbf{[eV]} & $\mathbf{\Delta E_g}$ & $\mathbf{\Delta IB_1}$ & $\mathbf{\Delta IB_2}$ & $\mathbf{\Delta IB_3}$ \\[0.5ex]
\hline
20, 8  & 27.21 & $-23$ & $+47$ & $+26$ & $-22$ \\
20, 8  & 54.42 & $-26$ & $+30$ & $+23$ & $-14$ \\
30, 12 & 27.21 & $-23$ & $+87$ & $+46$ & $-8$ \\
40, 12 & 54.42 & $-5$  & $+3$  & $0$   & $-1$ \\
49, 12$^{*}$ & 27.21 & $-24$ & $+80$ & $+46$ & $-9$ \\
50, 12$^{\dagger}$ & 54.42 & $-4$ & $+2$ & $0$ & $-1$ \\
59, 12$^{*}$ & 54.42 & $0$ & $0$ & $0$ & $0$ \\[0.5ex]
\hline
\rule{0pt}{3ex}\textbf{GN - FE} & --- & $\mathbf{+24}$ & $\mathbf{-22}$ & $\mathbf{-23}$ & $\mathbf{-18}$ \\[0.5ex]
\hline\hline
\end{tabular}
\caption{
Dependence of the differences between the Godby-Needs (GN) plasmon-pole model and full-frequency contour-deformation (CD) calculations on the frequency-grid parameters used for the BVB defect. Reported quantities correspond to band-gap and impurity-level differences ($\Delta=\mathrm{GN}-\mathrm{CD}$) in meV, where impurity-band positions are referenced to the valence-band maximum. Rows marked by an asterisk employ enhanced low-energy sampling obtained by merging the original frequency grid with an additional grid spanning the range 0-6 eV. The row marked by a dagger corresponds to a non-uniform grid obtained by augmenting the 30 $\Re$, 12 $\Im$, $\omega_{\max}=27.21$ eV grid with 20 additional frequencies between 27.21 and 54.42 eV. The final row shows the difference between the GN and Farid-Engel (FE) plasmon-pole models.
}
\label{tab:bvb_grid_convergence}
\end{table*}

While the GN model performs very similarly to the CD technique for a defect realising an insulating structure at low concentration, its performance is much worse in the case of the PV defect.
The plasmon-pole models do not reproduce the band gap accurately at any of the three investigated $\textbf{k}$-points (\autoref{tab:pv_grid_convergence}).
Furthermore, we observe that the accuracy is highly impurity band dependent.
The position of the impurity band responsible for conduction (IB$_1$) is reproduced fairly accurately at all three reported $\mathbf{k}$-points, whereas substantially larger differences are observed for the position of the empty IB$_2$.
Since both the band gap and IB$_2$ position are shifted towards higher energies in the CD calculation relative to GN model, the overall dispersion width of  IB$_2$ remains relatively similar in both approaches.
By examining the \autoref{tab:pv_grid_convergence} further, it is apparent that increasing the density of the uniformly sampled frequency grid leads to systematic convergence of the direct band gap (CBM-VBM at $\Gamma$).
In contrast, the valence- and conduction-band-edge positions at different $\mathbf{k}$-points, as well as the impurity-level energies, exhibit a non-monotonic dependence on the frequency grid
This suggests that the resulting quasiparticle energies depend not only on the density of the frequency grid but also on the precise distribution of sampling points along the frequency axis.
To analyse this behaviour, we merge the two densest grids (40 $\Re$, 16 $\Im$ and 60 $\Re$, 20 $\Im$ grids employing $\omega_{\Re{\mathrm{max}}}=54.42$ eV) with an auxiliary low-energy grid containing 20 real-frequency points spanning the range 0-6 eV and recalculate the self-energy.
Indeed, after augmenting both grids with dense sampling of the sub-band-gap frequency range, the resulting quasiparticle energies become nearly identical (see the 59 $\Re$, 16 $\Im$ and 79 $\Re$, 20 $\Im$ grids in \autoref{tab:pv_grid_convergence}).
This demonstrates that the previously observed non-monotonic behaviour originates primarily from insufficient resolution of low-energy screening features rather than from the total number of frequency points itself.
Consequently, accurate impurity-level positions, as well as valence- and conduction-band-edge energies at non-$\Gamma$ $\mathbf{k}$-points, require particularly dense sampling of the sub-band-gap frequency range, whereas uniformly sampled grids may lead to misleading convergence behaviour.
Furthermore, the FE model reproduces the CD values with lower accuracy than the GN model, in agreement with our previous observations.

We conclude that the GN plasmon-pole model provides an accurate description of low-concentration diamond defects containing deep empty impurity bands while leaving the host valence- and conduction-band edges largely unchanged.
In contrast, significantly larger differences between the plasmon-pole and full-frequency approaches are observed for the PV defect, where a partially occupied impurity band gives rise to impurity-band conduction.
For such systems, accurate full-frequency calculations require particularly dense sampling of the sub-band-gap frequency range, as uniform frequency grids can lead to misleading convergence behaviour.
In all investigated cases, the GN model consistently outperforms the FE model and should therefore be preferred whenever computational constraints preclude the use of full-frequency techniques.

\begin{table*}[htbp]
\centering
\begin{tabular}{cccc|ccc|ccc}
\hline\hline
\multicolumn{10}{c}{\textbf{ Phosphorus-Vacancy 1.85$\%$ GN $-$ CD [meV]}} \\
\rule{0pt}{3ex} & & \multicolumn{2}{c}{$\Gamma$} & \multicolumn{3}{c}{$\mathbf{k}_{\mathrm{IB_{2,min}}}$} & \multicolumn{3}{c}{$\mathbf{k}_{\mathrm{IB_{2,max}}}$} \\
\rule{0pt}{2.5ex}\textbf{Points ($\Re,\Im$)} & $\mathbf{\omega_{\max}}$ \textbf{[eV]} & $\mathbf{\Delta E_g}$ & $\mathbf{\Delta IB_1}$ & $\mathbf{\Delta E_g}$ & $\mathbf{\Delta IB_1}$ & $\mathbf{\Delta IB_2}$ & $\mathbf{\Delta E_g}$ & $\mathbf{\Delta IB_1}$ & $\mathbf{\Delta IB_2}$ \\[0.5ex]
\hline
\rule{0pt}{2.5ex}20, 8   & 27.21 & $-92$  & $-76$ & $-125$ & $-47$ & $-128$ & $-140$ & $-19$ & $-255$ \\
30, 12  & 27.21 & $-103$ & $+22$ & $-81$  & $+14$ & $-101$ & $-94$  & $+34$ & $-107$ \\
20, 8   & 54.42 & $-73$  & $+3$  & $-75$  & $-2$  & $-96$  & $-81$  & $+18$ & $-109$ \\
40, 16  & 54.42 & $-111$ & $-46$ & $-140$ & $-39$ & $-156$ & $-149$ & $+5$  & $-240$ \\
60, 20  & 54.42 & $-113$ & $+39$ & $-86$  & $+20$ & $-117$ & $-96$  & $+49$ & $-96$  \\
59, 16$^{*}$ & 54.42 & $-112$ & $-13$ & $-107$ & $+3$  & $-125$ & $-124$ & $+34$ & $-150$ \\
79, 20$^{*}$ & 54.42 & $-116$ & $-5$  & $-109$ & $+4$  & $-131$ & $-124$ & $+39$ & $-145$ \\ [0.5ex]
\hline
\rule{0pt}{3ex}\textbf{GN - FE} & --- & $\mathbf{+26}$ & $\mathbf{-27}$ & $\mathbf{+44}$ & $\mathbf{-32}$ & $\mathbf{+27}$ & $\mathbf{+22}$ & $\mathbf{-111}$ & $\mathbf{+39}$ \\[0.5ex]
\hline\hline
\end{tabular}

\caption{
Dependence of the differences between the Godby-Needs (GN) plasmon-pole model and full-frequency contour-deformation (CD) calculations on the frequency-grid parameters used for the PV defect. Reported quantities correspond to band-gap and impurity-level differences ($\Delta=\mathrm{GN}-\mathrm{CD}$) in meV, where $\Delta E_g$ denotes the band-gap difference and impurity-band positions are referenced to the valence-band maximum at the corresponding $\mathbf{k}$-point. Rows marked by an asterisk employ enhanced low-energy sampling obtained by merging the original frequency grid with an additional grid spanning the range 0-6 eV. The final row shows the difference between the GN and Farid--Engel (FE) plasmon-pole models.
}
\label{tab:pv_grid_convergence}
\end{table*}

\subsection{Charged diamond supercells - Positevely charged phosphorus (c. 6.25$\%$) and negatively charged phosphorus-vacancy (c. 1.85$\%$) defects}

\begin{figure}[htb]
\centering
\includegraphics[width=1.0\columnwidth]{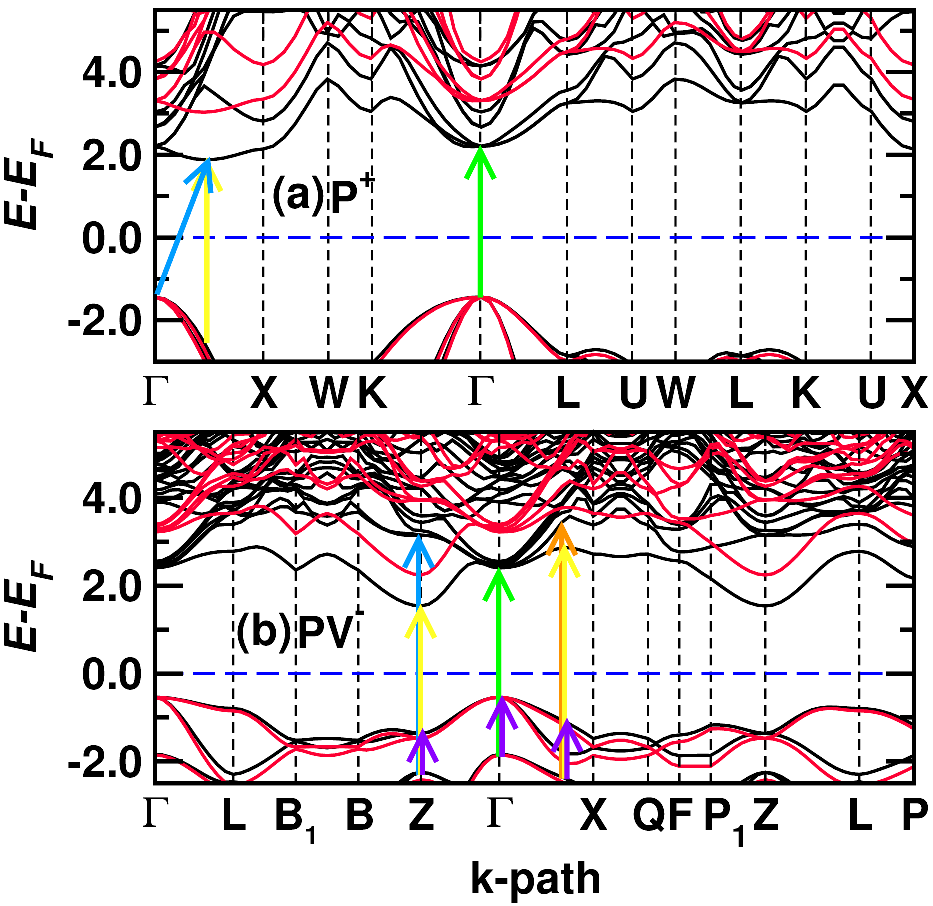}
\caption{Electronic band structures of (a) $\mathrm{P}^{+}$ and (b) PV$^{-}$ defects. The black and red lines correspond to the DFT and GW-corrected band structures, respectively. The Fermi level is set to 0 eV relative to the DFT band structure and is indicated by the dashed blue line. The coloured arrows indicate the quasiparticle transitions considered in the comparison between the GN and CD approaches. For $\mathrm{P}^{+}$, the arrows represent $\Delta \mathrm{VBM}_{\Gamma}$ (green), $\Delta \mathrm{CBM}_{3/11}$ (yellow), and $\Delta \mathrm{E}_{g}$ (blue). For PV$^{-}$, the longest arrows indicate the transitions between the valence-band maximum and conduction-band minimum at $\Gamma$ (green), $\mathbf{k}_{\mathrm{IB}_{2,\min}}$ (blue), and $\mathbf{k}_{\mathrm{IB}_{2,\max}}$ (orange), while the shorter arrows denote transitions from the valence-band maximum to the first and second impurity bands, $\Delta \mathrm{IB}_{1}$ (purple) and $\Delta \mathrm{IB}_{2}$ (yellow), respectively.}
\label{fig:BS_Charged}
\end{figure}

The P$^+$ system at a dopant concentration of 6.25$\%$ represents a highly degenerate n-type semiconductor in which the phosphorus donor has been ionised by removing one electron.
In contrast, the PV$^-$ system is obtained from the neutral PV defect discussed in \autoref{sec:BVB_PV} by adding one electron, thereby fully occupying the previously partially filled impurity band.
As a result, both systems exhibit insulating electronic structures.
As shown in \autoref{fig:BS_Charged}, the band edges of P$^+$ closely resemble those of the B-doped structure at the same dopant concentration discussed in \autoref{sec:B_P}, while the band structure of PV$^-$ remains very similar to that of its neutral counterpart apart from the corresponding energy shifts.
Therefore, we report the band gaps, band-edge differences and impurity-band positions at the same \textbf{k}-points as for the corresponding neutral systems.
Namely, for the P$^+$ system we consider $\Gamma$ and $\mathbf{k}_{\mathrm{CBM}}=(\nicefrac{3}{11},\nicefrac{3}{11},0)$, while for PV$^-$ we report values at $\Gamma$, $\mathbf{k}_{\mathrm{IB_{2,min}}}=(\nicefrac{2}{5},\nicefrac{2}{5},\nicefrac{2}{5})$ and $\mathbf{k}_{\mathrm{IB_{2,max}}}=(-\nicefrac{1}{5},\nicefrac{1}{5},0)$.

By examining the different frequency grids in \autoref{tab:charged_defects}, we observe that the differences between the GN and CD calculations depend only weakly on the frequency integration parameters.
This indicates that the reported energy differences are already well converged with respect to the frequency grid when relatively coarse sampling is employed.
Remarkably, the GN model reproduces all reported CD values with a high degree of accuracy.
Previously, the largest discrepancies between the plasmon-pole and full-frequency approaches were observed for the heavily doped metallic-like systems and for systems exhibiting impurity-band conduction.
This observation suggests that the breakdown of the plasmon-pole approximation is not primarily determined by defect concentration itself, but rather by the presence of low-energy electronic excitations associated with metallicity or impurity-band conduction.
Furthermore, the GN model slightly outperforms the FE model for most reported quantities.
Although the FE model yields marginally smaller deviations from the CD reference for $\Delta E_g$ and $\Delta VBM_{\Gamma}$ of P$^+$, these isolated cases do not change the overall trend that the GN model provides the most consistent agreement with the CD calculations.

\begin{table*}[htbp]
\centering
\begin{tabular}{cc|ccc}
\hline\hline
\multicolumn{5}{c}{\textbf{Positively Charged Phosphorus 6.25\% GN $-$ CD [meV]}} \\
\rule{0pt}{2.5ex}\textbf{Points ($\Re,\Im$)} & $\mathbf{\omega_{\max}}$ [eV] & $\mathbf{\Delta VBM_{\Gamma}}$ & $\mathbf{\Delta CBM_{3/11}}$ & $\mathbf{\Delta E_g}$ \\
\hline
20, 8  & 54.42 & $-37$ & $-28$ & $-34$ \\
20, 8  & 27.21 & $-36$ & $-25$ & $-33$ \\
30, 12 & 54.42 & $-35$ & $-24$ & $-32$ \\[0.5ex]
\hline
\textbf{GN $-$ FE} & --- & $\mathbf{-58}$ & $\mathbf{-76}$ & $\mathbf{-56}$ \\
\hline\hline
\end{tabular}

\vspace{0.5em} %

\begin{tabular}{cc|cc|ccc|ccc}
\multicolumn{10}{c}{\textbf{Negatively Charged Phosphorus-Vacancy 1.85\% GN $-$ CD [meV]}} \\
\rule{0pt}{3ex} & & \multicolumn{2}{c|}{$\Gamma$} & \multicolumn{3}{c|}{$\mathbf{k}_{\mathrm{IB_{2,min}}}$} & \multicolumn{3}{c}{$\mathbf{k}_{\mathrm{IB_{2,max}}}$} \\
\rule{0pt}{2.5ex}\textbf{Points ($\Re,\Im$)} & $\mathbf{\omega_{\max}}$ [eV] & $\mathbf{\Delta E_g}$ & $\mathbf{\Delta IB_1}$ & $\mathbf{\Delta E_g}$ & $\mathbf{\Delta IB_1}$ & $\mathbf{\Delta IB_2}$ & $\mathbf{\Delta E_g}$ & $\mathbf{\Delta IB_1}$ & $\mathbf{\Delta IB_2}$ \\
\hline
20, 8  & 54.42 & $-22$ & $-8$ & $-10$ & $-2$ & $-17$ & $-17$ & $-8$ & $-14$ \\
20, 8  & 27.21 & $-22$ & $-8$ & $-12$ & $-3$ & $-18$ & $-19$ & $-9$ & $-17$ \\
30, 12 & 27.21 & $-22$ & $-8$ & $-11$ & $-3$ & $-18$ & $-18$ & $-9$ & $-16$ \\[0.5ex]
\hline
\textbf{GN $-$ FE} & --- & $\mathbf{+16}$ & $\mathbf{+2}$ & $\mathbf{+9}$ & $\mathbf{-1}$ & $\mathbf{0}$ & $\mathbf{+8}$ & $\mathbf{+1}$ & $\mathbf{+2}$ \\
\hline\hline
\end{tabular}
\caption{
Dependence of the differences between the Godby--Needs (GN) plasmon-pole model and full-frequency contour-deformation (CD) calculations on the frequency-grid parameters used for the positively charged phosphorus (P$^+$) and negatively charged phosphorus-vacancy (PV$^-$) defects. Reported quantities correspond to band-edge, band-gap and impurity-level differences ($\Delta=\mathrm{GN}-\mathrm{CD}$) in meV. For P$^+$, $\Delta VBM_{\Gamma}$ and $\Delta CBM_{3/11}$ denote the differences in the valence- and conduction-band-edge positions at $\Gamma$ and $\mathbf{k}_{\mathrm{CBM}}=(\nicefrac{3}{11},\nicefrac{3}{11},0)$, respectively. For PV$^-$, $\Delta E_g$ denotes the band-gap difference and impurity-band positions are referenced to the valence-band maximum at the corresponding $\mathbf{k}$-point. The final row in each block shows the difference between the GN and Farid--Engel (FE) plasmon-pole models.
}
\label{tab:charged_defects}
\end{table*}

\subsection{Limiting cases: From pristine diamond to metals}
\label{sec:limit_cases}

\begin{figure}[htb]
\centering
\includegraphics[width=1.0\columnwidth]{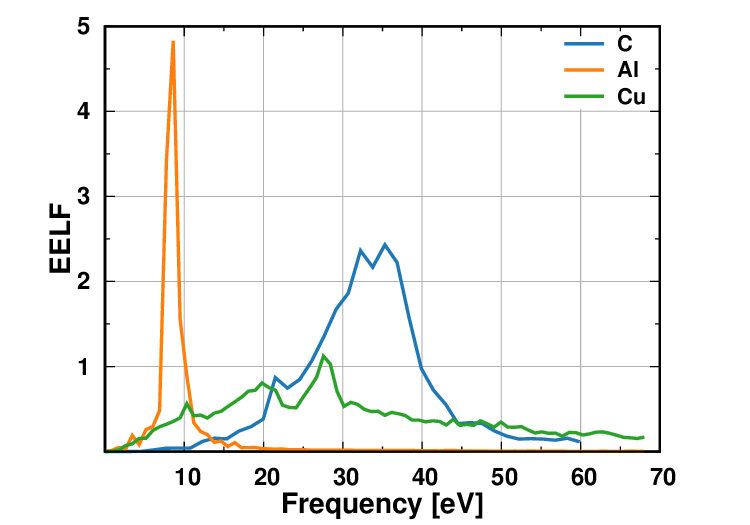}
\caption{Electron energy-loss functions (EELFs) of pristine diamond, aluminium and copper, showing their contrasting spectral features.
}
\label{fig:EELF}
\end{figure}

To place the results for the doped-diamond systems in a broader context, we assess the performance of the plasmon-pole models for reference systems spanning the range from pristine diamond to metals.
Pristine diamond serves as the insulating reference, while aluminium (Al) and copper (Cu) provide two contrasting metallic cases with markedly different electronic structures and screening characteristics. 
Al is a nearly-free-electron-like \(sp\) metal, whose energy-loss function is dominated by a single pronounced plasmon peak \cite{PhysRevB.39.8198}. 
In contrast, interband transitions involving the occupied \(3d\) states in Cu contribute additional structure to the dielectric response, resulting in a broader and more complex energy-loss spectrum \cite{10.1063/1.3243762, PhysRevB.64.115111}.
This contrast is also reflected in the calculated energy-loss functions shown in \autoref{fig:EELF}. 
This comparison allows us to investigate whether the performance of the plasmon-pole approximation is determined primarily by metallicity itself or by the complexity of the screening response.
As for previously discussed systems, for pure diamond, we consider band-edge energy differences of the VBM at $\Gamma$ and the CBM at $\mathbf{k}_{\mathrm{CBM}}=(\nicefrac{2}{5},\nicefrac{2}{5},0)$, together with the resulting band-gap width ($E_g$).
Since metallic systems do not have a band gap, we instead consider selected quasiparticle transitions between occupied and unoccupied states that cross the Fermi level. We choose different high-symmetry $\textbf{k}$-points, namely $\mathbf{k}_{\mathrm{\Gamma}}$, $\mathbf{k}_{\mathrm{L}}=(\nicefrac{10}{21},0,0)$, $\mathbf{k}_{\mathrm{X}}=(\nicefrac{10}{21},\nicefrac{10}{21},0)$ and $\mathbf{k}_{\mathrm{W}}=(\nicefrac{-6}{21},\nicefrac{10}{21},\nicefrac{5}{21})$ to cover a range of transition energies. 
We note that the considered $\textbf{k}$-points are always the points of the Monkhorst-Pack mesh closest to the corresponding high-symmetry points.
In the following discussion, we use the densest frequency grid, comprising 80 $\Re$ and 20 $\Im$ frequencies, as the reference.

As shown in \autoref{tab:limiting_cases_qp}, the differences between the GN and CD results for pristine diamond are relatively small, with the band-gap difference reaching a maximum magnitude of $\sim$30 meV. 
This is consistent with expected good performance of the GN model for insulators. 
However, this good agreement is not shared by all plasmon-pole models. 
The FE model performs considerably worse: compared with CD, it overestimates the band gap by $\sim$60 meV and gives a CBM energy difference of around 117 meV.
As expected, the CD results for pristine diamond are also relatively insensitive to the frequency-grid density. 
In particular, the 20 $\Re$, 8 $\Im$ grid gives results within a few meV of those obtained with the densest grid for all quantities considered.

Interestingly, for aluminium, the GN model reproduces the CD results very accurately for the selected transitions at $\mathbf{k}_{\mathrm{W}}$, and $\mathbf{k}_{\mathrm{X}}$, corresponding to transition energies of up to approximately 6.5 eV with differences below $\sim$ 12 meV.
These results are comparable to those obtained for pristine diamond. 
However, for the higher energy transitions at $\mathbf{k}_{\mathrm{L}}$, and $\mathbf{k}_{\mathrm{\Gamma}}$, the GN to CD differences increase substantially, reaching $\sim$325 and even $\sim$1017 meV, respectively.
Thus, even for this relatively simple metal, the accuracy of the GN model depends strongly on the energy of the selected transitions.
Similarly to the pristine diamond, the transition energies converge quickly with the CD grid density.
In contrast to our previous results, the FE model significantly outperforms GN for most of the considered transitions. The notable exception is the transition at $\mathbf{k}_{\mathrm{W}}$, where FE performs considerably worse relative to GN.  
This highlights the strong $\textbf{k}$-point dependence of the relative performance of the two plasmon-pole models.
For copper, the performance of the GN model is considerably poorer. 
Even for the relatively low-energy transition at $\mathbf{k}_{\mathrm{X}}$, with an energy of $\sim$2.31 eV the difference from CD reaches $\sim$312 meV.
For the higher-energy transition at $\mathbf{k}_{\mathrm{\Gamma}}$, at $\sim$25.3 eV, the difference increases to around 407 meV.
This is smaller than the corresponding error for aluminium, suggesting weaker dependence of the GN and CD difference on the transition energy.
As in aluminium, the FE model performs better than GN for some transitions, but this improvement is not consistent across all $\textbf{k}$-points, with the transition at $\mathbf{k}_{\mathrm{L}}$ being an exception. 
The CD frequency-grid convergence is also achieved with relatively coarse grids, although it is transition-dependent, with some quantities showing more noticeable changes as the grid is increased.

These results demonstrate that metallicity alone does not determine whether a full-frequency treatment is necessary. 
The comparison between aluminium and copper shows that the performance of plasmon-pole models depends strongly on the material and the selected quasiparticle transition. 
For aluminium, whose screening response is relatively simple, the GN model reproduces the CD results very accurately for the lower-energy transitions, with an agreement comparable to that obtained for pristine diamond. 
However, this agreement deteriorates rapidly for higher-energy transitions. 
In copper, by contrast, the differences between CD and GN are already substantial for the relatively low-energy transition considered, and exhibit a weaker dependence on transition energy than in aluminium.
While studies of insulators often focus primarily on the band edges and band gap, investigations of metals may require quasiparticle energies over a much broader energy range, for instance, to enable comparison with photoemission and inverse photoemission spectroscopy. 
Consequently, plasmon-pole models can provide an accurate and computationally efficient description of selected transitions in relatively simple metals, but their reliability depends on the complexity of the screening response and the energy range considered.
Overall, the FE model tends to provide better agreement with CD for the metallic systems considered, although this improvement is not uniform across all transitions.
Finally, the CD frequency-grid convergence is generally achieved with coarser grids for these reference systems than for the defect-containing diamond systems discussed earlier.

\begin{figure}[htb]
\centering
\includegraphics[width=1.0\columnwidth]{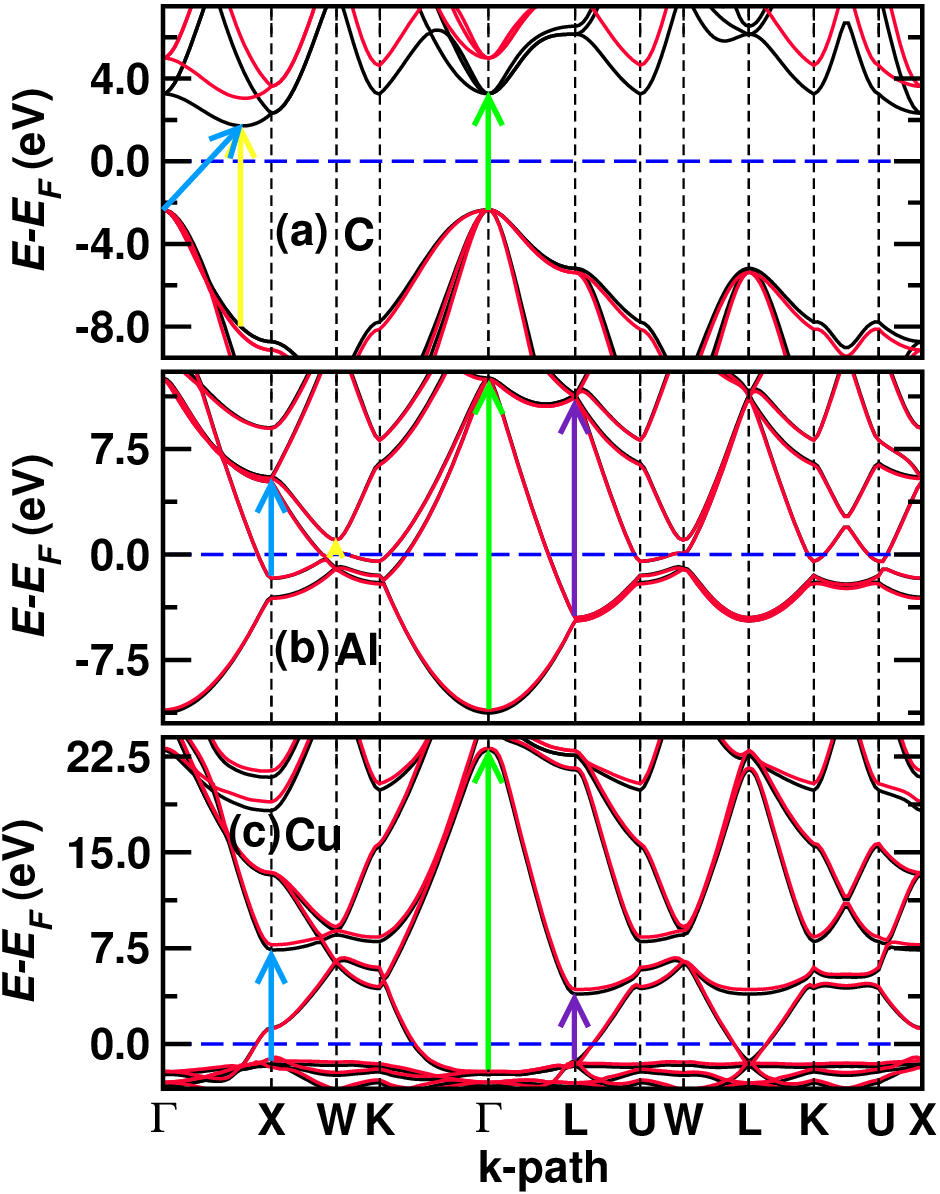}
\caption{Electronic band structures of (a) diamond, (b) aluminium (Al), and (c) copper (Cu). The black and red lines correspond to the DFT and GW-corrected band structures, respectively. The Fermi level is set to 0 eV relative to the DFT band structure and is indicated by the dashed blue line. The coloured arrows indicate the quasiparticle transitions considered in the comparison between the GN and CD approaches: for diamond, $\Delta \mathrm{VBM}_{\Gamma}$ (green), $\Delta \mathrm{CBM}_{2/5}$ (yellow), and $\Delta \mathrm{E}_{g}$ (blue); for Al and Cu, $\Delta \mathrm{E}_{\Gamma}$ (green), $\Delta \mathrm{E}_{L}$ (purple), $\Delta \mathrm{E}_{W}$ (yellow), and $\Delta \mathrm{E}_{X}$ (blue).
}
\label{fig:BS_Limiting}
\end{figure}

\begin{table*}[htbp]
\centering
\scriptsize
\begin{tabular}{cc|ccc|cccc|ccc}
\hline\hline
\rule{0pt}{3ex}
& & \multicolumn{3}{c|}{\textbf{Diamond GN - CD [meV]}}
& \multicolumn{4}{c|}{\textbf{Aluminium GN - CD [meV]}}
& \multicolumn{3}{c}{\textbf{Copper GN - CD [meV]}} \\

\rule{0pt}{2.5ex}
\textbf{Points ($\Re$, $\Im$)}
& $\mathbf{\omega_{\mathrm{max}}}$ \textbf{[eV]}
& $\mathbf{\Delta VBM_{\Gamma}}$
& $\mathbf{\Delta CBM_{2/5}}$
& $\mathbf{\Delta E_g}$
& $\mathbf{\Delta E_{\Gamma}}$
& $\mathbf{\Delta E_L}$
& $\mathbf{\Delta E_W}$
& $\mathbf{\Delta E_X}$
& $\mathbf{\Delta E_{\Gamma}}$
& $\mathbf{\Delta E_L}$
& $\mathbf{\Delta E_X}$ \\
[0.5ex]
\hline
\rule{0pt}{2.5ex}%
20, 8  & 54.42
& $-18.8$ & $-0.1$ & $-30.7$
& $-990.3$ & $-310.2$ & $-9.7$ & $-11.3$
& $-377.0$ & $+227.6$ & $-279.0$ \\

20, 8  & 27.21
& $-17.8$ & $+2.3$ & $-30.0$
& $-1021.7$ & $-325.4$ & $-11.0$ & $-9.6$
& $-384.8$ & $+222.8$ & $-279.3$ \\

40, 16 & 54.42
& $-16.3$ & $+2.9$ & $-30.0$
& $-1016.2$ & $-323.8$ & $-11.5$ & $-7.0$
& $-401.8$ & $+225.1$ & $-308.7$ \\

80, 20 & 68.03
& $-16.1$ & $+2.9$ & $-30.0$
& $-1017.4$ & $-324.5$ & $-11.3$ & $-5.1$
& $-406.7$ & $+223.2$ & $-312.4$ \\
[0.5ex]
\hline
\multicolumn{2}{c|}{\rule{0pt}{3ex}\textbf{GN--FE}}
& $\mathbf{-86.9}$ & $\mathbf{-120.5}$ & $\mathbf{-90.1}$
& $\mathbf{-622.4}$ & $\mathbf{-259.8}$ & $\mathbf{+70.7}$ & $\mathbf{-3.5}$
& $\mathbf{-101.6}$ & $\mathbf{-19.6}$ & $\mathbf{-546.4}$ \\
[0.5ex]
\hline
\multicolumn{2}{c|}{\rule{0pt}{3ex}\textbf{Transition energy [eV]}}
& --- & --- & ---
& $\sim23.5$ & $\sim15.0$ & $\sim1.14$ & $\sim6.49$
& $\sim25.3$ & $\sim6.03$ & $\sim2.31$ \\
[0.5ex]
\hline\hline
\end{tabular}
\caption{Dependence of the differences between the Godby--Needs (GN) plasmon-pole model and full-frequency contour-deformation (CD) calculations on the frequency-grid parameters used in the CD treatment for pristine diamond, aluminium and copper. For pristine diamond, the reported quantities correspond to band-edge and band-gap differences, while for aluminium and copper they correspond to selected quasiparticle transitions crossing the Fermi level at the indicated high-symmetry points ($\Delta = \mathrm{GN}-\mathrm{CD}$). All differences are given in meV. The maximum real-frequency value used in the CD frequency grid is also reported. The GN--FE row shows the differences between the GN and Farid--Engel (FE) plasmon-pole models. The final row gives the approximate energies of the selected transitions in aluminium and copper, in eV.}
\label{tab:limiting_cases_qp}
\end{table*}

\subsection{Why does Godby-Needs model fail? Analysis of the imaginary-frequency dielectric response}

The Godby-Needs (GN) plasmon-pole model approximates the frequency dependence of the inverse dielectric function using a single effective pole. 
Although the model describes the response through a single pole, its parameters are determined from two explicitly calculated values of the inverse dielectric function: the static value and its value at a finite imaginary frequency.
To assess the validity of this approximation, we compare the GN-reconstructed dielectric response with the explicitly calculated full-frequency results obtained using contour deformation (CD).
We focus on the imaginary-frequency axis because it provides a direct means of assessing how well the GN model reproduces the dielectric response beyond the two points used to determine its parameters. 
Moreover, the imaginary-frequency response enters directly into the frequency integration of the GW self-energy in the CD approach, making this comparison particularly relevant to the resulting quasiparticle energies.
For simplicity, the present analysis focuses on the head of the inverse dielectric matrix, $\epsilon^{-1}_{00}(\mathbf q,i\omega)$, evaluated at the $\Gamma$ point ($\mathbf q=0$). 
Thus, throughout the following, we omit the reciprocal-lattice indices and the wavevector dependence, and use the shorthand $\epsilon^{-1}(i\omega)$ to denote $\epsilon^{-1}_{00}(\mathbf q=0,i\omega)$.

In the implementation used in \textsc{abinit} \cite{GONZE20092582}, the inverse dielectric function within the GN model is expressed as
\begin{equation}
\epsilon^{-1}_{\mathrm{GN}}(i\omega)
=
1-\frac{\Omega^2}{\omega^2+\widetilde{\omega}^2},
\label{eq:GN_model}
\end{equation}
where $\Omega$ and $\widetilde{\omega}$ are the two effective pole parameters. 
These parameters are determined by requiring the model to reproduce the explicitly calculated inverse dielectric function at two frequencies: the static limit and a finite imaginary fitting frequency $i\omega_0$. Defining
\begin{equation}
a=\epsilon^{-1}(0),
\qquad
b=\epsilon^{-1}(i\omega_0).
\label{eq:GN_fitting_points}
\end{equation}
the two fitting conditions become
\begin{equation}
a=1-\frac{\Omega^2}{\widetilde{\omega}^2},
\qquad
b=1-\frac{\Omega^2}{\omega_0^2+\widetilde{\omega}^2}.
\label{eq:GN_constraints}
\end{equation}
Solving these equations for the effective pole parameters yields
\begin{equation}
\widetilde{\omega}^2
=
\frac{1-b}{b-a}\omega_0^2,
\qquad
\Omega^2=(1-a)\widetilde{\omega}^2.
\label{eq:GN_parameters}
\end{equation}
The finite imaginary fitting frequency $i\omega_0$, specified through the \texttt{ppmfrq} input variable, is typically chosen based on a Drude-model estimate of the plasma frequency.

To analyse the quality of the GN approximation, we evaluate the mean absolute error ($\Delta_{\mathrm{MAE}}$), the root mean square error ($\Delta_{\mathrm{RMSE}}$) between the GN and CD dielectric responses, the maximum absolute difference ($\Delta_{\max}$), and the imaginary frequency at which this maximum occurs ($\omega(\Delta_{\max})$).
Due to the different convergence requirements of the individual systems, the error metrics are evaluated using the densest available CD imaginary-frequency grid for each system. 
Consequently, the results do not correspond to a common frequency sampling.
Nevertheless, we expect the overall trends to be reasonably robust with respect to these differences in sampling.
This is supported by the fact that the coarsest grids were sufficient for systems exhibiting good agreement between GN and CD, and that the corresponding QP transition energies had already converged with respect to the CD frequency-grid density.  
Inspection of \autoref{tab:GN_CD_screening} reveals two distinct groups of systems. 
The first exhibits relatively large deviations between GN and CD, with mean absolute errors of approximately 0.05. This group includes B- and PV-doped diamond, as well as copper. 
The second group shows substantially better agreement, with mean absolute errors around 0.01, and comprises pristine diamond, BVB-, P$^+$-, PV$^-$-doped diamond, and aluminium. 
P-doped diamond falls between these two groups, with an intermediate mean absolute error of $\sim$0.017.
Although it is also degenerately doped, its substantially lower doping concentration compared with B-doped diamond may account for this intermediate behaviour.
These trends are consistent with the differences observed in the QP transition energies; systems exhibiting larger discrepancies in the imaginary-frequency dielectric response also tend to show larger differences between GN and CD in their QP transition energies.
For B- and PV-doped diamond, the largest deviations occur at similar low imaginary frequencies, around 4 eV.
This indicates that the poorer performance of the GN approximation in these systems is particularly pronounced in the low-frequency screening response.
In PV, this discrepancy may be related to the presence of the localised defect states, whereas in B-doped diamond the B-derived states are strongly hybridised with the valence band.
Notably, both systems also exhibit substantial differences between GN and CD in the QP transition energies.
Furthermore, P$^+$-, PV$^-$-doped diamond exhibit relatively small deviations between the GN and CD dielectric responses, in contrast to the substantially larger discrepancies observed for PV and highly boron-doped diamond. 
This is consistent with the good agreement between the corresponding GN and CD QP energies and suggests that the quality of the plasmon-pole representation depends strongly on the defect configuration and charge state.
The comparison between aluminium and copper demonstrates that metallicity alone is not a reliable indicator of the suitability of the GN approximation.
Despite both systems being metallic, aluminium exhibits a quality of agreement comparable to pristine diamond, whereas copper shows substantially larger deviations. 
This suggests that the complexity of the screening response, rather than metallic character itself, is crucial in determining the accuracy of the plasmon-pole approximation.

\begin{figure}[htb]
\centering
\includegraphics[width=1.0\columnwidth]{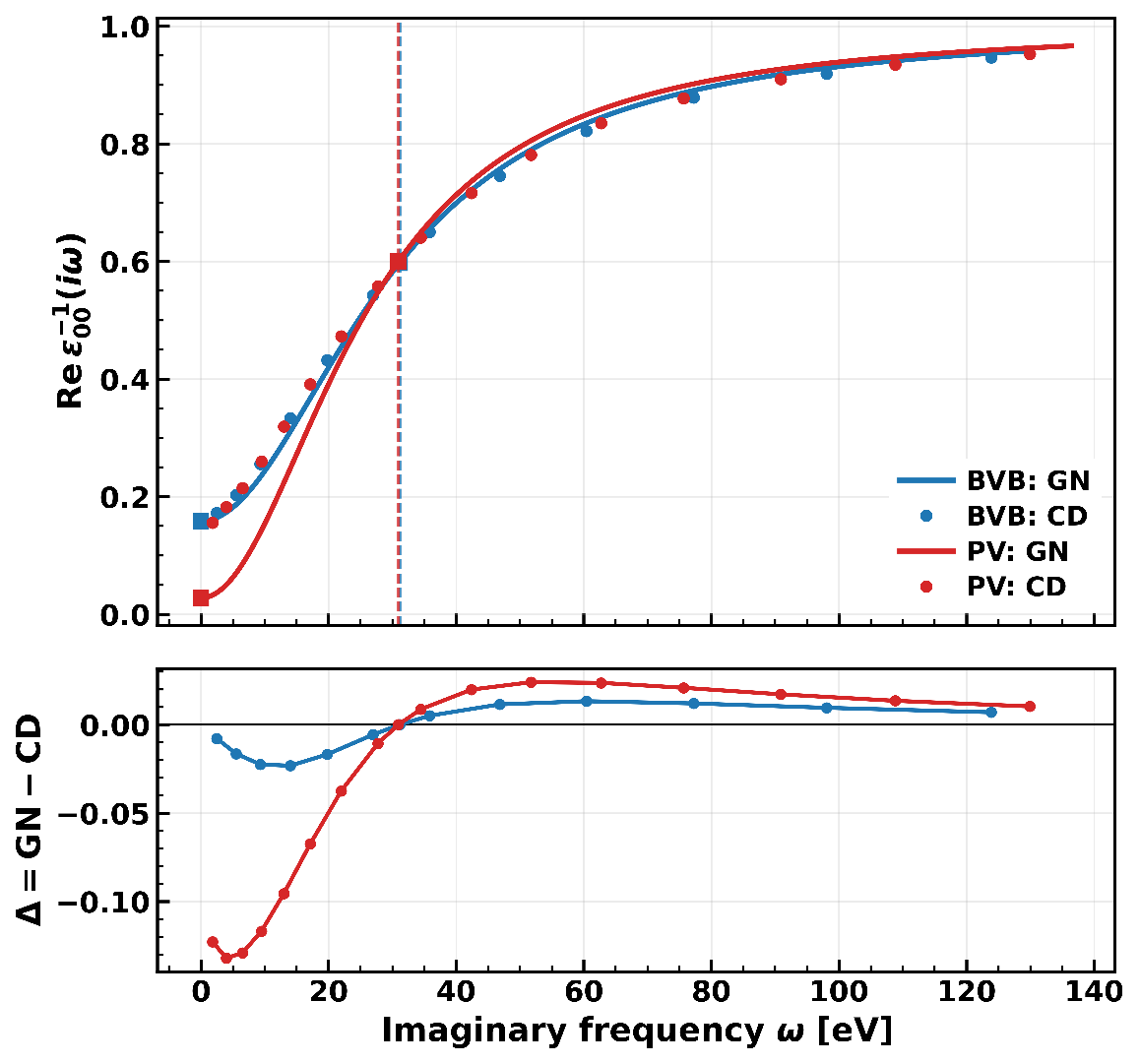}
\caption{Comparison of the dielectric response along the imaginary-frequency axis for the head of the inverse dielectric matrix in the BVB and PV defect systems. Solid lines represent the GN model, while circles show the full-frequency CD results. Square markers indicate the two GN fitting points, corresponding to the static limit and the finite imaginary frequency $i\omega_0$, which is also marked by a vertical dashed line. The lower panel shows the difference between the GN and CD results.
}
\label{fig:BVB_vs_PV}
\end{figure}

A particularly interesting comparison can be made between the BVB and PV systems, which exhibit markedly different agreement between the GN and CD dielectric responses as shown in \autoref{fig:BVB_vs_PV}.
In the case of BVB, the GN approximation reproduces the CD imaginary-frequency dielectric response remarkably well over the entire frequency range with a maximum deviation of only $\sim$0.023. 
This good representation of the screening is accompanied by good agreement between the GN and CD QP transition energies. 
In contrast, the PV system exhibits substantially larger deviations, particularly at low imaginary frequencies, where GN significantly underestimates the CD response. 
The maximum deviation reaches approximately 0.132 around 4 eV.
This is also the system for which large QP transition errors are observed for both the impurity states and the band gap.
Interestingly, the low-frequency region exhibiting the largest discrepancies is also the region for which particularly dense frequency sampling was required to achieve convergence in the CD calculations.
Although these two observations concern different aspects of the calculation, they both point towards a more intricate low-energy screening response in PV than in BVB. 
This may indicate that the more intricate low-energy screening response in PV contributes to the substantially poorer performance of the single-pole GN approximation in this system.

\begin{table*}[htbp]
\centering
\scriptsize
\begin{tabular}{l|c|c|ccc|c}
\hline\hline
\rule{0pt}{3ex}%
\textbf{System}
& $\mathbf{N_\omega}$
& $\mathbf{i\omega_0}$ \textbf{[eV]}
& $\mathbf{\Delta_{\mathrm{MAE}}}$
& $\mathbf{\Delta_{\mathrm{RMSE}}}$
& $\mathbf{\Delta_{\max}}$
& $\boldsymbol{\omega(\Delta_{\max})}$ \textbf{[eV]} \\
[0.5ex]
\hline
\rule{0pt}{2.5ex}%
B 6.25\%          & 16 & 30.79 & 0.05399 & 0.07132 & 0.13378 & 3.96  \\
P 0.4\%           & 16 & 31.29 & 0.01716 & 0.01957 & 0.03263 & 9.60  \\
BVB 0.4\%         & 13 & 31.15 & 0.01160 & 0.01333 & 0.02321 & 13.99 \\
PV 1.85\%         & 17 & 30.95 & 0.04998 & 0.06885 & 0.13204 & 3.98  \\
P$^+$ 6.25\%         & 12 & 30.83 & 0.01072 & 0.01177 & 0.01949 & 13.84 \\
PV$^-$ 1.85\%        & 16 & 30.75 & 0.01064 & 0.01192 & 0.02079 & 12.92 \\
C                 & 20 & 31.27 & 0.01060 & 0.01173 & 0.01858 & 12.59 \\
Al                & 20 & 15.88 & 0.01155 & 0.01654 & 0.03478 & 3.68  \\
Cu                & 20 & 48.27 & 0.05677 & 0.07366 & 0.14887 & 15.04 \\
[0.5ex]
\hline\hline
\end{tabular}
\caption{Comparison of the Godby-Needs (GN) plasmon-pole model and full-frequency contour-deformation (CD) calculations for the imaginary-frequency head of the inverse dielectric matrix at $\Gamma$. $N_\omega$ denotes the number of available CD imaginary-frequency points, $\omega_0$ is the GN imaginary fitting frequency, $\Delta_{\mathrm{MAE}}$ and $\Delta_{\mathrm{RMSE}}$ are the mean absolute error and root mean square error, respectively, between the GN and CD dielectric responses, $\Delta_{\max}$ is the maximum absolute difference, and $\omega(\Delta_{\max})$ is the imaginary frequency at which this maximum occurs. All dielectric-response differences are dimensionless, while frequencies are given in eV. The error metrics are evaluated using the respective CD imaginary-frequency grids of each system and therefore do not correspond to a common frequency sampling.}
\label{tab:GN_CD_screening}
\end{table*}

As discussed above, if the finite imaginary fitting frequency $i\omega_0$ is not specified by the user via \texttt{ppmfrq}, \textsc{abinit} automatically uses a value obtained from the Drude-model plasmon frequency.
For doped diamond, this value is consistently close to 31 eV (see \autoref{tab:GN_CD_screening}), corresponding to the bulk diamond plasmon frequency, which is not significantly affected by the presence of defects.
With this in mind, we can investigate whether adjusting \texttt{ppmfrq} can improve the GN representation of the dielectric screening and, consequently, the QP transition energies in specific energy regions of interest, such as those associated with defect states.
However, since the single-pole model must describe the entire frequency range, improving its accuracy in one region may come at the expense of accuracy elsewhere.
For example, improving the description of defect-state transitions may lead to larger errors in the bulk band gap.
To assess this trade-off, we examine how varying the fitting frequency specified by \texttt{ppmfrq} affects both the agreement between the GN and CD dielectric responses and the resulting QP transition energies.
We focus on the systems for which the GN model showed the largest deviations from CD, namely B- and PV-doped diamond and copper.

\begin{figure*}[htb]
\centering
\includegraphics[width=1.0\textwidth]{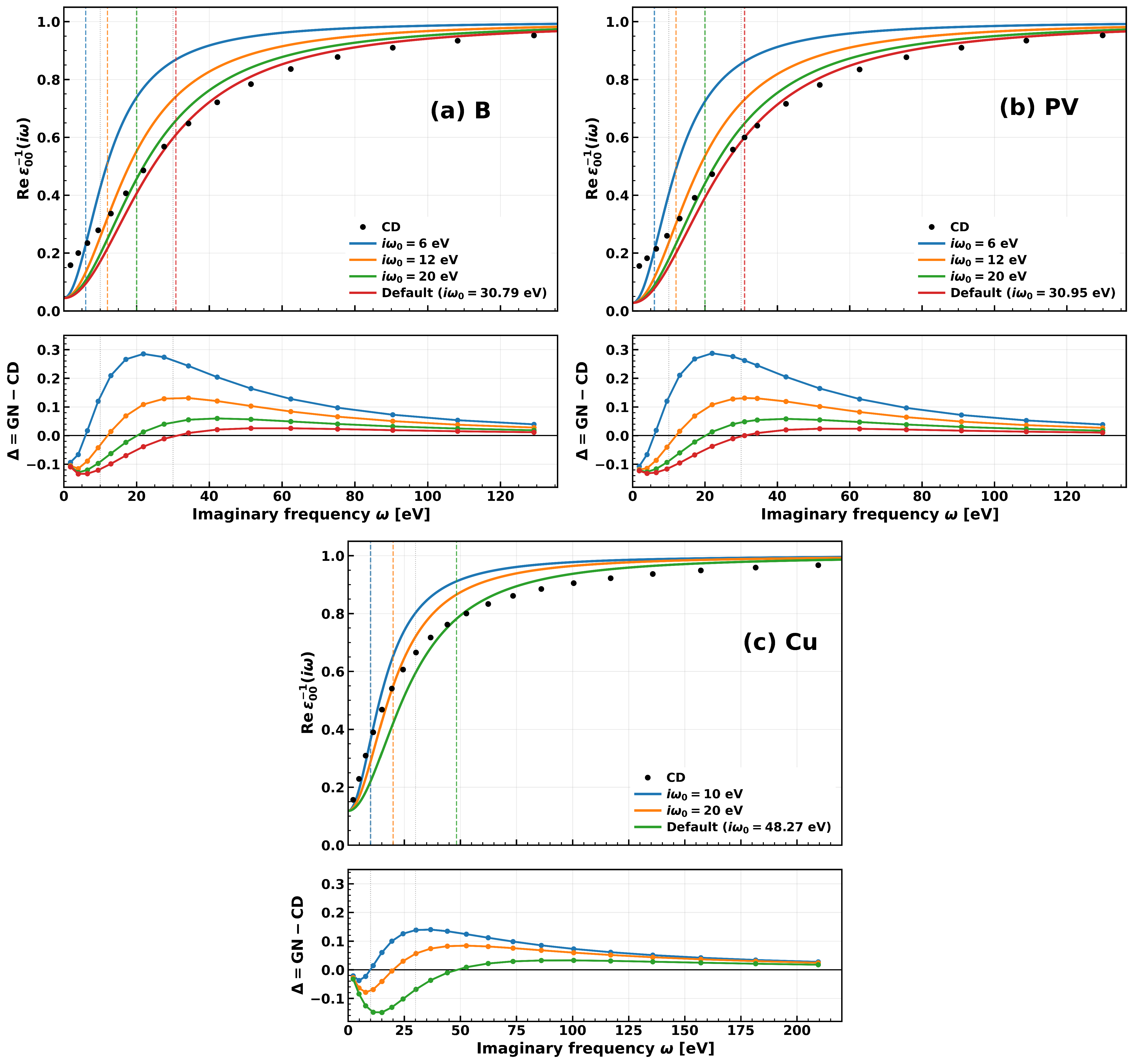}
\caption{Comparison of the imaginary-frequency dielectric response of the head of the inverse dielectric matrix at $\Gamma$, obtained using the Godby-Needs (GN) plasmon-pole model with different fitting frequencies and the full-frequency contour-deformation (CD) approach for (a) B-doped, (b) PV-doped diamond, and (c) copper. The upper panels show the real part of the inverse dielectric response, while the lower panels show the difference $\Delta = \mathrm{GN} - \mathrm{CD}$. Black symbols denote the CD imaginary-frequency points, and coloured curves represent the GN results for the indicated fitting frequencies.}
\label{fig:ppmfrq}
\end{figure*}

The effect of varying the fitting frequency on the dielectric response is summarised in \autoref{tab:ppmfrq_screening} and illustrated in \autoref{fig:ppmfrq}.
As expected, changing the fitting frequency redistributes the deviations across the imaginary-frequency range rather than uniformly improving the agreement.
For B- and PV-doped diamond, the default fitting frequency provides a relatively good description at intermediate and high frequencies, but underestimates the CD response at low frequencies.
Lowering the fitting frequency improves the description in the low-frequency region, but can lead to substantially larger deviations at intermediate frequencies.
In particular, the 6 eV fit gives a better description at low frequencies but performs considerably worse at intermediate frequencies. 
In contrast, the 20 eV fit substantially reduces the intermediate-frequency errors, although this comes at the expense of larger deviations in the low- and high-frequency regions.
These observations are reflected in the frequency-resolved errors reported in \autoref{tab:ppmfrq_screening}.
Cu exhibits a somewhat different behaviour as lowering the fitting frequency to 10 eV improves the low-frequency response, while the 20 eV fit provides a more balanced description over the full frequency range and gives the smallest overall dielectric-response error among the tested values.

We next examine whether these changes in the dielectric response are reflected in the QP transition energies.
The GN results are compared with the full-frequency CD results, using the densest CD frequency grid as the reference; the corresponding differences are reported in \autoref{tab:ppmfrq_QP}.
The results show that the optimal fitting frequency depends not only on the system but also on the particular QP transition considered.
For B-doped diamond, reducing the fitting frequency leads to a clear improvement in the agreement for the band-edge transitions.
In particular, the absolute deviation of the VBM transition decreases continuously, from approximately 232 meV at the default fitting frequency to 131 meV at 6 eV.
The band-gap deviation follows a similar trend, whereas the CBM transition is less sensitive to the choice of fitting frequency. 
Interestingly, this is consistent with the low sensitivity of the CBM transition to the CD frequency-grid density discussed in \autoref{sec:B_P}.
This improvement in the QP transition energies is not accompanied by a better overall dielectric-response fit.
Rather, changing the fitting frequency redistributes the dielectric-response error across the frequency range.
This illustrates that a better global representation of the dielectric response does not necessarily translate into better agreement for a particular QP transition.

The behaviour of PV-doped diamond is more state-dependent.
As shown in \autoref{fig:ppmfrq}, the CD dielectric response exhibits a pronounced upward increase at low imaginary frequencies.
This sharp change in the frequency dependence cannot be adequately captured by the single-pole GN model, even when the fitting frequency is lowered.
Although changing $\omega_0$ modifies the description of the low-frequency response, it does not reproduce the rapid increase observed in the CD results.
Consequently, the resulting changes in the QP transition energies are also state-dependent. 
Lowering the fitting frequency improves the band-gap agreement and reduces the deviations for some impurity-band transitions, but worsens the agreement for others.
Thus, no single fitting frequency provides a consistent improvement across all transitions.

A similarly non-uniform behaviour is observed for Cu.
Although a fitting frequency of 20 eV gives the best overall dielectric-response agreement among the tested values, this does not lead to a uniform improvement in the QP transition energies.
The agreement improves for the L and X transitions, while it deteriorates for the transition at $\Gamma$.
Choosing a lower fitting frequency of 10 eV also improves the low-frequency dielectric response, but does not consistently improve the QP results.

Overall, these results demonstrate that the choice of fitting frequency involves a trade-off between the description of different frequency regions of the dielectric response and the accuracy of individual QP transitions.
In particular, optimising the GN model against the dielectric response as a whole is not equivalent to optimising it for specific transitions of interest.
The impact of tuning \texttt{ppmfrq} is therefore strongly system- and state-dependent. 
Moreover, the PV results illustrate that certain features of the frequency-dependent screening, such as the pronounced low-frequency increase, cannot be adequately represented by the single-pole GN model.

\begin{table*}[htbp]
\centering
\scriptsize
\begin{tabular}{l|c|c|ccc|ccc}
\hline\hline
\rule{0pt}{3ex}%
\textbf{System}
& $\mathbf{N_\omega}$
& $\boldsymbol{i\omega_0}$ \textbf{[eV]}
& $\boldsymbol{\Delta_{\mathrm{MAE}}}$
& $\boldsymbol{\Delta_{\mathrm{RMSE}}}$
& $\boldsymbol{\Delta_{\max}}$
& $\boldsymbol{\Delta_{\mathrm{MAE}}^{\mathrm{low}}}$
& $\boldsymbol{\Delta_{\mathrm{MAE}}^{\mathrm{mid}}}$
& $\boldsymbol{\Delta_{\mathrm{MAE}}^{\mathrm{high}}}$ \\
[0.5ex]
\hline
\rule{0pt}{2.5ex}%
\multirow{4}{*}{B 6.25\%}
& \multirow{4}{*}{16}
& 6.00  & 0.14576 & 0.16983 & 0.28501 & 0.07417 & 0.25850 & 0.12518 \\
& & 12.00 & 0.08078 & 0.08865 & 0.13095 & 0.08795 & 0.08007 & 0.07755 \\
& & 20.00 & 0.05805 & 0.06807 & 0.12852 & 0.11342 & 0.03484 & 0.04198 \\
& & 30.79* & 0.05399 & 0.07132 & 0.13378 & 0.12420 & 0.05463 & 0.01856 \\
\hline
\multirow{4}{*}{PV 1.85\%}
& \multirow{4}{*}{17}
& 6.00  & 0.15390 & 0.17786 & 0.28716 & 0.07801 & 0.26022 & 0.14037 \\
& & 12.00 & 0.08343 & 0.09166 & 0.13084 & 0.08993 & 0.07982 & 0.08215 \\
& & 20.00 & 0.05683 & 0.06699 & 0.12694 & 0.11468 & 0.03391 & 0.04130 \\
& & 30.95* & 0.04998 & 0.06885 & 0.13204 & 0.12516 & 0.05276 & 0.01533 \\
\hline
\multirow{3}{*}{Cu}
& \multirow{3}{*}{20}
& 10.00  & 0.07512 & 0.08629 & 0.14016 & 0.02731 & 0.07505 & 0.08617 \\
& & 20.00  & 0.05401 & 0.05857 & 0.08403 & 0.05670 & 0.03600 & 0.05893 \\
& & 48.27* & 0.05677 & 0.07366 & 0.14887 & 0.08092 & 0.13258 & 0.02787 \\
[0.5ex]
\hline\hline
\end{tabular}
\caption{Comparison of the Godby--Needs (GN) plasmon-pole model and full-frequency contour-deformation (CD) calculations for different fitting frequencies $\omega_0$. An asterisk indicates the default fitting frequency selected by \textsc{abinit}. $\mathrm{N_\omega}$ denotes the number of available CD imaginary-frequency points. $\Delta_{\mathrm{MAE}}$, $\Delta_{\mathrm{RMSE}}$, and $\Delta_{\max}$ denote the overall mean absolute error, root mean square error, and maximum absolute difference, respectively, between the GN and CD dielectric responses. $\Delta_{\mathrm{MAE}}^{\mathrm{low}}$, $\Delta_{\mathrm{MAE}}^{\mathrm{mid}}$, and $\Delta_{\mathrm{MAE}}^{\mathrm{high}}$ denote the mean absolute errors over the low ($0 \leq \omega < 10$ eV), intermediate ($10 \leq \omega < 30$ eV), and high ($\omega \geq 30$ eV) imaginary-frequency intervals, respectively. All dielectric-response errors are dimensionless.}
\label{tab:ppmfrq_screening}
\end{table*}

\begin{table*}[htbp]
\centering
\scriptsize

\begin{tabular}{cc|ccc}
\hline\hline
\multicolumn{5}{c}{\textbf{Boron 6.25\% GN $-$ CD [meV]}} \\
\rule{0pt}{2.5ex}%
$\mathbf{i\omega_0}$ \textbf{[eV]}
& 
& $\mathbf{\Delta VBM_{\Gamma}}$
& $\mathbf{\Delta CBM_{3/11}}$
& $\mathbf{\Delta E_g}$ \\
\hline
6.00  & & $-130.7$ & $-96.6$  & $-140.6$ \\
12.00 & & $-206.7$ & $-123.9$ & $-212.1$ \\
20.00 & & $-225.1$ & $-126.3$ & $-229.7$ \\
30.79$^*$ & & $-231.8$ & $-125.5$ & $-235.8$ \\
\hline\hline
\end{tabular}

\vspace{0.8em}

\begin{tabular}{cc|ccc}
\multicolumn{5}{c}{\textbf{Copper GN $-$ CD [meV]}} \\
\rule{0pt}{2.5ex}%
$\mathbf{i\omega_0}$ \textbf{[eV]}
&
& $\mathbf{\Delta E_{\Gamma}}$
& $\mathbf{\Delta E_L}$
& $\mathbf{\Delta E_X}$ \\
\hline
10.00 & & $-684.7$ & $+85.1$  & $+110.6$ \\
20.00 & & $-727.2$ & $+58.2$  & $-82.8$ \\
48.27$^*$ & & $-406.7$ & $+223.2$ & $-312.4$ \\
\hline\hline
\end{tabular}

\vspace{1em}

\begin{tabular}{cc|cc|ccc|ccc}
\multicolumn{10}{c}{\textbf{Phosphorus-vacancy 1.85\% GN $-$ CD [meV]}} \\
\rule{0pt}{3ex}
& & \multicolumn{2}{c|}{$\Gamma$}
& \multicolumn{3}{c|}{$\mathbf{k}_{\mathrm{IB}_{2,\min}}$}
& \multicolumn{3}{c}{$\mathbf{k}_{\mathrm{IB}_{2,\max}}$} \\
\rule{0pt}{2.5ex}%
$\mathbf{i\omega_0}$ \textbf{[eV]}
& $\mathbf{}$
& $\mathbf{\Delta E_g}$
& $\mathbf{\Delta IB_1}$
& $\mathbf{\Delta E_g}$
& $\mathbf{\Delta IB_1}$
& $\mathbf{\Delta IB_2}$
& $\mathbf{\Delta E_g}$
& $\mathbf{\Delta IB_1}$
& $\mathbf{\Delta IB_2}$ \\
\hline
6.00
& & $-69.3$ & $-55.0$
& $-69.9$ & $-18.6$ & $-81.1$
& $-94.5$ & $-2.5$ & $-151.1$ \\

12.00
& & $-93.4$ & $-36.9$
& $-83.6$ & $-6.9$ & $-108.6$
& $-109.9$ & $+17.4$ & $-157.6$ \\

20.00
& & $-106.3$ & $-12.1$
& $-99.0$ & $+0.6$ & $-124.9$
& $-116.7$ & $+32.9$ & $-146.6$ \\

30.95$^*$
& & $-115.8$ & $-4.6$
& $-108.7$ & $+4.4$ & $-131.3$
& $-123.9$ & $+39.3$ & $-144.5$ \\
\hline\hline
\end{tabular}

\caption{
Dependence of the differences between the Godby--Needs (GN) plasmon-pole model and full-frequency contour-deformation (CD) quasiparticle transition energies on the fitting frequency $\omega_0$ for B-doped diamond, copper, and neutral phosphorus-vacancy (PV) diamond ($\Delta=\mathrm{GN}-\mathrm{CD}$). The CD results obtained using the densest frequency grid are taken as the reference. For B-doped diamond, $\mathrm{\Delta VBM_{\Gamma}}$ and $\mathrm{\Delta CBM_{3/11}}$ denote the differences in the valence-band maximum at $\Gamma$ and the conduction-band minimum at the indicated band index, respectively, while $\mathrm{\Delta E_g}$ denotes the band-gap difference. For PV, $\mathrm{\Delta E_g}$ denotes the band-gap difference and impurity-band positions (IB) are referenced to the VBM at the corresponding $\mathbf{k}$-point. For Cu, the reported quantities correspond to selected QP transitions at the indicated high-symmetry points. All differences are given in meV. An asterisk indicates the default fitting frequency selected by \textsc{abinit}.
}
\label{tab:ppmfrq_QP}
\end{table*}

\section{Conclusions}
\label{sec:conclusions}

In this work, we assessed the performance of plasmon-pole and full-frequency GW approaches for a range of doped and defective diamond systems, including degenerately doped diamond, complex defects with deep intermediate bands, systems exhibiting impurity-band conduction, and charged defect supercells. 
Pristine diamond, aluminium and copper were also considered to place these findings in a broader context and assess the applicability of the plasmon-pole approximation to metallic systems.

Our results demonstrate that the Godby-Needs (GN) plasmon-pole model provides a reliable description of quasiparticle transition energies for a broad range of systems, including diamond at a doping concentration that already leads to degeneracy, charged defects, and insulating diamond defects with deep empty impurity bands.
However, larger deviations from full-frequency contour-deformation (CD) calculations emerge for highly doped diamond and systems exhibiting impurity-band conduction. 
The comparison with aluminium and copper further demonstrates that metallicity alone does not determine the accuracy of the plasmon-pole approximation. 
Rather, the performance of GN depends on the complexity of the screening response and the quasiparticle energy range considered. 
This distinction is particularly relevant for metals, for which quasiparticle energies over a broad energy range may be needed, whereas for aluminium the GN model provides good agreement with CD for low-energy transitions.

The analysis of the imaginary-frequency dielectric response provides additional insight into these differences. 
While the GN model reproduces the CD screening remarkably well for several of the investigated systems, larger discrepancies arise in systems with more intricate low-frequency responses. 
Our analysis further shows that adjusting the GN fitting frequency can improve the agreement for selected quasiparticle transitions, although this does not necessarily improve the overall dielectric-response fit or all transitions simultaneously. 
Thus, the optimal fitting frequency is system- and state-dependent, and a globally improved representation of the screening does not necessarily translate into improved quasiparticle transition energies.

These findings provide practical guidance for selecting an appropriate GW approach and frequency integration strategy for doped and defective semiconductors.
The GN model offers a computationally efficient and generally reliable alternative to full-frequency calculations when the screening response is adequately captured by a single-pole representation, and the energy range of interest is relatively limited.
In contrast, systems exhibiting complex low-energy screening or requiring quasiparticle energies over a broad range may benefit from explicit full-frequency treatments.
Our results further demonstrate that the convergence of full-frequency calculations depends not only on the number of sampling points but also on their distribution along the frequency axis, which should be adapted to the electronic structure and quasiparticle quantities of interest.
For degenerately doped semiconductors, a relatively limited frequency range with enhanced low-energy sampling already recovers a substantial fraction of the full-frequency correction, suggesting that extending the integration range to higher energies is not always necessary.
Conversely, for insulating defects with deep empty impurity bands, extending the frequency range towards higher energies proves more beneficial than further refining the sub-band-gap sampling, whereas systems exhibiting impurity-band conduction require particularly dense sampling of the sub-band-gap region to accurately resolve impurity-related quasiparticle energies.
These contrasting convergence behaviours highlight the importance of tailoring frequency grids to the system rather than relying on uniformly increasing the number of frequency points or the integration range.
For charged defect systems, relatively coarse frequency grids already yield well-converged quasiparticle energy differences, further illustrating that the required sampling effort can vary substantially between systems.
When full-frequency calculations are computationally prohibitive, the GN model generally provides a more consistent alternative than the Farid--Engel model for the systems investigated here.
Although our study focuses on diamond, these considerations may also provide useful guidance for GW calculations of other wide-gap semiconductors containing dopants, defects and complex low-energy electronic excitations.

\section*{Acknowledgements}
This work was supported by the project ``The Energy Conversion and Storage'', funded as project No. CZ.02.01.01/00/22\_008/0004617 by Programme Johannes Amos Commenius, call Excellent Research.
This work was supported by the Ministry of Education, Youth and Sports of the Czech Republic through the e-INFRA CZ (ID:90254).
The access to the computational infrastructure of the OP VVV funded project CZ.02.1.01/0.0/0.0/16\_019/0000765 ``Research Center for Informatics'' is also gratefully acknowledged.

\end{document}